\documentclass{birkmult}
\usepackage{float}
\usepackage{tikz-cd}
\usepackage{caption}
\usepackage{amssymb}
\usepackage[colorlinks=true, linkcolor=blue, citecolor=blue, urlcolor=blue]{hyperref}

 \newtheorem{theorem}{Theorem}
 \newtheorem{corollary}{Corollary}
 \newtheorem{lemma}{Lemma}
\newtheorem{fact}{Fact}
 \newtheorem{proposition}{Proposition}
 \theoremstyle{definition}
 \newtheorem{definition}{Definition}
 \theoremstyle{remark}
 
 \newtheorem{example}{Example}[section]
 \numberwithin{equation}{section}

\begin{document}

\vspace{0.5cm}

\title[Inclusion systems in the category of L-sets and Fuzzy Algebras]{Inclusion systems in the categories of L-sets and Fuzzy Algebras}
 \vspace{0.5cm}

\author[F.Skarpelos]{Foivos Skarpelos}
\thanks{Supported by NTUA E.L.K.E PhD scholarship}
\address{Department of Mathematics, School of Applied Mathematical and Physical Science, National Technical University of Athens. 9 Iroon Polytechniou str, 15772, Zografou, Greece}
\email{f-skarp@hotmail.com}

\author[P.Stefaneas]{Petros Stefaneas}
\address{Department of Mathematics, School of Applied Mathematical and Physical Science, National Technical University of Athens. 9 Iroon Polytechniou str, 15772, Zografou, Greece}
\email{petrosstefaneas@gmail.com}


\begin{abstract}
Let $L$ be a complete lattice. We construct two epi inclusion systems for $Set(L)$ of $L-$fuzzy sets by lifting the usual inclusion-surjection system of $Set$ along the forgetful functor, and using initial and final lifts of morphisms. The \textit{closed} inclusion system factors through images with the ``membership values" of the codomain, while the \textit{strong} inclusion system factors through images whose values are the joins of values over each fiber. We study the fundamental properties of inclusion systems proving that the strong inclusion system is both complete -its abstract inclusions represent all categorical subobject classes uniquely- and regular -its abstract surjections are exactly the regular epimorphisms of $Set(L)$. Furthermore we study the varieties, equational satisfaction, and projective objects of $Set(L)$ relative to the classes defined by the two inclusion systems (abstract inclusions for subobjects and abstract surjections for homomorphic images). Finally we lift those inclusion systems to categories of $L-$fuzzy algebras with crisp operators. Under the additional assumption that $L$ is a frame, the strong system also lifts and the resulting inclusion systems are found to also be regular; its abstract surjections are the regular epimorphisms on categories of fuzzy algebras.
\end{abstract}

%%% ----------------------------------------------------------------------
\maketitle
%%% ----------------------------------------------------------------------
%\tableofcontents

\section{Introduction}

The goal of the present work is to construct and study the properties of \emph{inclusion systems} in the category of $L-$fuzzy sets and lift such results to various categories of fuzzy algebras and their varieties. This study allows the application of various categorical equational definability notions in those categories.

An inclusion system is a categorical structure that resembles factorization systems' notion of ``every morphism having a unique, up to unique isomorphism, factorization'' but makes the uniqueness condition stricter to ``every morphism having a unique factorization''. Inclusion systems are categorical abstraction of the epi-inclusion factorization in the category of Sets, and provide a notion of subobject that is also a unique morphism rather than a collection of monics. The notion arose in the institution-theoretic tradition of abstract model theory~\cite{DGS} in order to satisfy the need in programming and formal specification for notions of pure uniqueness instead of the algebraic and categorical demand uniqueness up to isomorphism. Since then they have been useful, among other things, for various results in abstract model theory (see some of many applications in~\cite{diaconescubook}), in categorical frameworks generalizing axiomatizability~\cite{axiom}, and in formal specification~\cite{diaconescututu}.

Inclusion systems have been studied in various categories, as have been various notions of fuzzy inclusion in sets. However, the literature in categories of $L-$fuzzy objects (sets, groups, algebras, etc.) seems to regard only their factorization systems. The goal of this work is to enrich the understanding of $L$-fuzzy categories through inclusion systems as a means to facilitate further study of their interaction with notions of categorical axiomatizability and definability in the future. Furthermore, in a more historical note, this paper enables an encounter between between two different traditions, who share common origins: it seems fitting to study the factorizations of various $L$-categories, which themselves owe much to Goguen's founding work in the categorical understanding of fuzziness~\cite{goguenphd, vsets, LFS, LOIC}, under the specific notion of uniqueness of factorization Goguen later helped counstruct and progress~\cite{DGS}.

Every $L$-set morphism has possible factorizations through various valuations of the image of the underlying $Set$-factorization. We show that of those valuations, the two extremal determine two (categorically) canonical (in relation to the forgetful functor to $Set$) inclusion systems of $Set(L)$. Out of those two, the \emph{strong inclusion system} has very interesting features: its abstract surjections coincide with the regular epimorphism structure of $Set(L)$, and its abstract inclusions provide canonical representatives of categorical/mono subobjects. Therefore it is suitable to provide the framework to develop algebraic objects on $Set(L)$ like varieties, projectives, equations, and a theory of equational definability. Finally, both of those inclusion systems lift (under conditions for the value-set) to categories of $L-$algebras, and the strong system is also regular.

More specifically, we follow the path laid down in Rosu and Cazanescu's work for studying inclusion systems in a category, and the equational definability frameworks founded on those systems in~\cite{wis1, wis2, axiom}. In section 2 we use the categorical method established in~\cite{wis1} in order to construct two inclusion systems, namely the \emph{closed inclusion system} and the \emph{strong inclusion system} in $Set(L)$, for $L$ being at least a complete lattice. This method uses the forgetful functor $Set(L)\rightarrow Set$, and a property similar but weaker than $Set(L)$ with the forgetful functor being topological. The resulting classes of abstract inclusions and abstract surjections correspond to well-studied morphism classes in $Set(L)$~\cite{goguenphd,stout92,stout95,solovyov2,solovyov3,castelnovo}. However, when proven to constitute inclusion systems they are viewed under new light, various new consequences follow their organization under inclusion systems rather than factorization systems. In the rest of section 2 and in section 3 we investigate various properties of those inclusion systems. We show that the strong inclusion system is complete, implying that any mono is factorizable through a strong inclusion after an isomorphism, and also that the strong inclusion system is regular. Those properties indicate that the strong inclusion system of $Set(L)$ is the natural choice for the definability results on $Set(L)$ that follow.

In section 4 the categoric variant of the HSP Theorem is used for each inclusion system in order to obtain characterizations of varieties on $Set(L)$, and several concrete examples. Furthermore we study the projective objects relative to each inclusion system, proving that the projectives for the strong inclusion systems are the $L$-sets that have values completely non-empty-join-prime elements of $L$. The results of this section allow the application of Rosu's Inclusion Equational Logic (IEL)~\cite{axiom} framework to the category of $L$-sets and describe notions of equations and satisfaction in categorical terms.

Some of the most important developments in this paper are located in section 5, where we use the same categorical method of Section 2, to lift the inclusion systems of $Set(L)$ to categories corresponding to various notions of $L$-fuzzy $\Sigma$-algebras and $L$-varieties with crisp equality (in the sense of the tradition initiated in Rozenfeld's \textit{fuzzy groups}~\cite{fuzzygroups}) through the forgetful functor $Alg_\Sigma(L)\rightarrow Set(L)$. The closed inclusion systems on $L$-algebras we introduced are closely related to the proper factorization systems of~\cite{castelnovo}. The strong inclusion systems, under the additional condition of $L$ being a frame, is proven to be \textit{regular} for those kinds of categories of algebras, i.e. its abstract surjections $\mathcal{E}_{str}^{Alg_\Sigma(L)}$ are proven to be exactly the regular epimorphisms of $Alg_\Sigma(L)$.

Note that for the approach of this work inclusion itself is a crisp notion, and therefore distinct from the rich literature treating inclusion between $L$-sets as a graded value itself~\cite{belohlavecbook,madrid,kehagias}. The study of this approach, though relevant and interesting, is out of the scope of this work. Similarly in Section 5, when treating inclusion systems of $L-$algebras, we are not studying algebras where the notion of equality itself is graded~\cite{belohlavecbook,belohlavecFEL}.

\subsection{Inclusion Systems}

This section discusses all of the prerequisite notions of inclusion systems needed for the rest of this work. All of the definitions and examples in this section can be found in the foundational papers on inclusion systems~\cite{DGS,wis1,wis2} although with differences in terminology, and varying versions of equivalent definitions between them. The contemporary terminology can be found in~\cite{diaconescubook}.

\begin{definition}
    A \emph{factorization system}\footnote{Sometimes in the relevant literature called an \emph{orthogonal} factorization system.} in a category $\mathbb{C}$ is a pair $(\mathcal{E},\mathcal{M})$ of arrow classes\footnote{$\mathcal{E},\mathcal{M}$ usually are also taken as wide subcategories of $\mathbb{C}$, i.e. their object classes are equal, $|\mathcal{E}|=|\mathcal{M}|=|\mathbb{C}|$. Omitting this requirement would be a generalization of the definition, albeit not a useful one, thus from now on we will consider $\mathcal{E},\mathcal{M}$ to be wide.}, such that every arrow $f$ has a unique, up to unique isomorphism, factorization $f=r\circ l$, $r\in \mathcal{M},\, l\in \mathcal{E}$, all isomorphisms are contained in those classes, and they are closed under composition.
\end{definition}
A factorization system is called \emph{proper} when every morphism in $\mathcal{E}$ is epic and every morphism in $\mathcal{M}$ is mono. If only one of those hold, then it is called \emph{left-proper} and \emph{right-proper} respectively. 

\begin{definition}
    An \emph{inclusion\footnote{In the relevant literature it has become common to call inclusion systems the objects defined by Rosu and Cazanescu \cite{wis1} as \emph{weak inclusion systems}, while the objects defined earlier by Goguen, Diaconescu, Stefaneas \cite{DGS} as inclusion systems are usually called \emph{epi inclusion systems} } system} $<\mathcal{I,E}>$ in a category $\mathbb{C}$, is defined as two subcategories $\mathcal{I,E}$, with $|\mathcal{I}|=|\mathcal{E}|=|\mathbb{C}|$, such that:\begin{enumerate}
        \item every arrow $f$ in $\mathbb{C}$ can be factored uniquely as $f=i\circ e$ for some $e\in \mathcal{E}$ and $i\in \mathcal{I}$, and
        \item $\mathcal{I}$ is a partial order, i.e. for each pair of objects $x,y$ in $|\mathbb{C}|$, there is at most one arrow of $\mathcal{I}$ in $hom_{\mathbb{C}}(x,y)$, and furthermore, if for some objects $x,y$ both arrows $i_1: x\rightarrow y$ and $i_2: y\rightarrow x$ in $\mathcal{I}$ exist, then $x=y$ and $i_1=i_2=id_x$.
    \end{enumerate} 
\end{definition}
The main conceptual difference of inclusion systems to factorization systems is the uniqueness of factorization, as opposed to "uniqueness up to unique isomorphism'' of factorization system. Furthermore, the $\mathcal{E-}$component has been proven\cite{wis1} to be completely defined by the $\mathcal{I-}$component of the inclusion system (denoted $\mathcal{I, E_I}$ for this reason), and thus there is an alternative definition based only on $\mathcal{I}$:

\begin{proposition}
    $\mathcal{I}$ is an \emph{inclusion system} for a category $\mathbb{C}$, if it is a wide subcategory of $\mathbb{C}$, such that
    \begin{enumerate}
        \item $\mathcal{I}$ is a partial order.
        \item If $i\in \mathcal{I}$ and $i\circ f\in \mathcal{I}$, then $f\in \mathcal{I}$ ($\mathcal{I}$ is $\mathcal{I}-$left cancelable\footnote{Literature that uses diagrammatic order for composition calls this \emph{right cancelable}.}).
        \item For every arrow $f$ of $\mathbb{C}$ there is a factorization $f=i\circ e$, $i\in \mathcal{I}, e\in \mathcal{E}$.
    \end{enumerate}
 $\mathcal{E}$ is uniquely defined by $\mathcal{I}$ as follows: Given $\mathcal{I}$, an arrow $e$ of $\mathbb{C}$ is in $\mathcal{E}$ iff for each pair of morphisms $f,g$ in $\mathbb{C}$ and $i$ in $\mathcal{I}$ such that $i\circ f=g\circ e$, there exists a morphism $h$ such that $h\circ e=f$ and $i\circ h=g$. For this reason, $\mathcal{E}$ may be denoted $\mathcal{E_I}$. 
\end{proposition}

The arrows of $\mathcal{I}$ are called \textit{abstract inclusions} and the arrows of $\mathcal{E}$ are called \textit{abstract surjections}. The abstract surjections are not necessarily epimorphisms. If every abstract surjection is epi, then the inclusion system is called \textit{epi/epic}, and if furthermore it is a coequalizer, the inclusion system is called \emph{regular}. If $\mathcal{I}$ has least upper bounds, the inclusion system is said to \textit{have unions}.\par

Following are some examples of inclusion systems regularly referred to in relevant literature:
\begin{example}
    $Set$, the category of sets, has an inclusion system with set inclusions as abstract inclusions and surjective functions as abstract surjections.
\end{example}
The concept of inclusion systems is actually intended as the abstraction of the inclusion system of $Set$ to a categorical setting \cite{DGS}. This inclusion system is \emph{epi} and \emph{regular}.

\begin{example}
    $Top$, the category of topological spaces, has the \emph{strong} inclusion system of continuous inclusions  and final (i.e. to the \emph{final topology}) continuous surjections:
    \begin{align*}
        \mathcal{I}=\{f:(X,\tau)\rightarrow (X',\tau')\,|\: X\rightarrow X' \text{ is a set inclusion, \& } f \text{ is continuous} \}\\
        \mathcal{E=}\{f:(X,\tau)\rightarrow(X',\tau')\,|\: f \text{ is a continuous surjection \& } \tau'=\{A'\subseteq X'| f^{-1}(A')\in\tau\}\, \}
    \end{align*}
    and the \emph{closed} inclusion system of initial (i.e. from the \emph{initial topology}) continuous inclusions and continuous surjections:
    \begin{align*}
         \mathcal{I}=\{f:(X,\tau)\rightarrow (X',\tau')\,|\: X\rightarrow X' \text{ is a set inclusion, } f \text{ is continuous \& }\\ \tau \text{ is generated by } f^{-1}(A), A\in\tau' \}\\
        \mathcal{E=}\{f:(X,\tau)\rightarrow(X',\tau')\,|\: f \text{ is a continuous surjection}\}
    \end{align*}
\end{example}
The construction of initial and final topologies is the structure that is abstracted in constructing the so-called \emph{closed} and \emph{strong} (corresp.) inclusion systems~\cite{wis1} that we will study in the next section. \par
Finally, we present meaningful examples from the field of institution theory~\cite{goguen}\cite{diaconescubook}. Institution theory is a framework of abstract model theory, characterized by its use of categorical frameworks, independence from concrete logical systems, and rich applications in computing - especially specification programming. Inclusion systems were first defined within the community of institution theory, and the following example stems from the seminal papers on the concept~\cite{DGS}\cite{wis1}.

\begin{example}
    Let an institution $\mathbb{I}=(Sig^I, Mod^I, Sen^I,\models^I)$, and let $Sig^I$ the category of its signatures have an inclusion system. Let a set of sentences over a signature $\Sigma$: $E\subseteq Sen(\Sigma),\:\Sigma\in|Sig^I|$. $E^\bullet$ denotes the set of all $\Sigma-$sentences that are satisfied by all the $\Sigma-$models that satisfy $E$. A \emph{theory} is a pair $(\Sigma,E)$ with $\Sigma\in |Sig^I|$ and $E\subseteq Sen(\Sigma)$ such that $E^\bullet=E$. The category of theories of that institution is denoted $Th(\mathbb{I})$. The inclusion system of $Sig^I$ lifts to $Th(\mathbb{I})$ in two ways:\par
    The closed inclusion system:
    \begin{align*}
        \mathcal{I}=\{\phi:(\Sigma,E)\rightarrow(\Sigma', E')\,|\: \phi:\Sigma\hookrightarrow \Sigma' \text{ is a $Sig^I$ inclusion \& } E=Sen(\phi)^{-1}(E') \}\\
        \mathcal{E}=\{\phi:(\Sigma,E)\rightarrow(\Sigma', E')\,|\:\phi:\Sigma\rightarrow \Sigma' \text{ is a $Sig^I$ surjection}\}
    \end{align*}
    The strong inclusion system:
    \begin{align*}
        \mathcal{I}=\{\phi:(\Sigma,E)\rightarrow(\Sigma', E')\,|\: \phi:\Sigma\hookrightarrow \Sigma' \text{ is a $Sig^I$ inclusion}\}\\
        \mathcal{E}=\{\phi:(\Sigma,E)\rightarrow(\Sigma', E')\,|\:\phi:\Sigma\rightarrow \Sigma' \text{ is a $Sig^I$ surjection \& } E'=(Sen(\phi)(E))^\bullet\}
    \end{align*}
\end{example}\par

This example is especially interesting to modularization and formal specification. An abstract module is generally considered to be \emph{"some kind of a finite description for a presentation"}~\cite{DGS}. In this context the manipulation of systems through a module algebra is greatly benefited by the use of the \emph{unique} nature of the inclusion factorization, as opposed to the \emph{unique up to isomorphism} factorization of factorization systems~\cite{DGS}.

Given a category $\mathbb{C}$ with pullbacks, with an inclusion system, $\mathcal{I}$ is called a \emph{subcategory of strong inclusions} of $\mathbb{C}$ if for every two objects $A,B\in|\mathbb{C}|$, their \emph{union} (i.e. coproduct in $\mathcal{I}$) is the $\mathbb{C}$-pushout of their \emph{intersection} (i.e. product in $\mathcal{I}$).~\cite{wis2}

\subsection{$L$-sets and the category $Set(L)$}

An $L$-set \cite{LFS,goguenphd} is, conceptually speaking, a map $A:X\rightarrow L$ from a \emph{carrier} set $X$ to a \emph{value set} $L$ that is endowed with some ordering. When discussing $L$-fuzzy sets there is a variety of definitions depending on the order of $L$~\cite{goguenphd}. For example, the classic definition of \emph{fuzzy sets} due to Zadeh~\cite{zadeh} $L=[0,1]$, or in Goguen's fuzzy logic~\cite{LOIC} the requirement is for a residuated lattice\footnote{Specifically complete lattice ordered semigroup with left and right residuals.}. The most general, regarding the amount of structure presupposed, version of the concept is $V$-sets, where $V$ is just a partial order~\cite{vsets}. On the other hand, most abstract versions (abstract here implies $L$-fuzzy sets instead of $[0,1]$-valued ones) usually require $L$ being a complete lattice, or a completely distributive lattice~\cite{topoi}, in order to have enough structure to be\footnote{See~\cite{topoi} for part of the discussion on the foundations of fuzzy structures and the respective considerations on the value sets.}. For this section we suppose $L$ a partial order, and the results generally apply to all more restricted cases. For all the other sections of this paper $L$ will be considered a complete lattice, except when stated otherwise.

\begin{definition}
    \textbf{Category of $L$-sets.} The category of $L$-sets, denoted $Set(L)$, has $L$-sets $A:X\rightarrow L$ as objects, where $X\in|Set|$ and $L$ is a partial order. A morphism of $L$-sets $f:A\rightarrow B$ is a function $f':X\rightarrow Y$ between the carrier sets of $A,B$ such that $A(x)\leq_L B(f'(x))$ for all $x\in X$.
\end{definition}

Talking rigorously about $Set(L)$ over a partial order (\cite{goguenphd} see p.26, section 3.1), we should consider an $L$-set as a pair $(X,A:X\rightarrow L)$, and their morphisms as triples $f=(A,B,f')$. Usually it suffices to write only the mapping, for simplicity. There exists a (forgetful) functor $Set(L)\rightarrow Set$ sometimes called the \emph{carrier functor}, which operates as expected. If a function $f':X\rightarrow Y$ satisfies $A(x)\leq_L B(f'(x))$ for some $L$-sets $A,B$ with carriers $X,Y$ resp.  it may be called \emph{admissible} (for $A,B$). The admissible functions are exactly the ones that are carriers of an $L$-set morphism. $f'$ being admissible for $A,B$ is sufficient for $(A,B,f')$ to exist (\cite{goguenphd} see p.26, section 3.1). The identity arrow for an $L$-set $A:X\rightarrow L$ has as carrier the identity arrow of its carrier set $id_A'=id_X$.

Before proceeding to the main body of the paper, we discuss the monics, epis and isomorphisms of $Set(L)$, as they will clarify many of the results that will follow.
\begin{fact}\label{lset_fact}\cite{goguenphd}\footnote{p.27, Proposition 2 and Corollary 3}
\begin{enumerate}
    \item If $f$ is epi (corr. monic) then its carrier $f'$ is surjective (corr. injective).
    \item Let $f'$ be admissible for some $A,B\in |Set(L)|$. If $f'$ is surjective (corr. injective) then $(A,B,f')$ is an epimorphism (corr. monomorphism) for $Set(L)$.
    \item If $f$ is an isomorphism in $Set(L)$ then its carrier $f'$ is a bijection.
\end{enumerate}
\end{fact}
The first and second are proven in \cite{goguenphd}. The third follows by the first and by $Set$ being a balanced category\footnote{i.e. a category in which a morphism that is both a monomorphism and an epimorphism is also an isomorphism.}.

\begin{lemma}\label{carrier_iso_1}
    If $f$ is an $L$-set isomorphism $(f^{-1})'=(f')^{-1}$.
\end{lemma}
\begin{proof}
    By previous fact, $f:A\rightarrow B$ being an isomorphism implies its carrier is a bijection, therefore they both have inverses. $f$ being an isomorphism implies $f^{-1}\circ f =id_A$, therefore $(f^{-1}\circ f)'=id_X$ and by the carrier functor being a functor, $(f^{-1})'\circ f'= id_X$. $f'$ being an isomorphism implies $(f')^{-1}\circ f'=id_X$. Therefore $(f^{-1})'\circ f'=(f')^{-1}\circ f'$, and $f'$ being a set epimorphism implies $(f^{-1})'=(f')^{-1}$.
\end{proof}

\begin{proposition}\label{iso_char_1}
    If $f:A\rightarrow B$ is an $L$-set isomorphism then $A(x)= B(f'(x))$ for every $x\in X$ where $A:X\rightarrow L$.
\end{proposition}
\begin{proof}
Let $f:A\rightarrow B$ an $L$-set isomorphism and $A:X\rightarrow L$. Then its inverse $f^{-1}:B\rightarrow A$ exists. Therefore for all $x\in X$ we have
    $A(x)\leq_L B(f'(x)) \leq_L A((f^{-1})'(f'(x))) = A(f'^{-1}(f'(x)))=A(id_X(x)) = A(x)$. The $\leq_L$ follow by $f$ and $f^{-1}$ being $L$-set morphisms and the first equality by Lemma \ref{carrier_iso_1}. Therefore $A(x)=B(f'(x))$.
\end{proof}

\begin{proposition}\label{iso_char_2}
    If $f':X\rightarrow Y$ is a bijection and $A(x)=B(f'(x))$ for every $x\in X$ for $A,B$ some $L$-sets over $X,Y$ correspondingly, then $(f')^{-1}$ is also admissible, $f$ is an $L$-set isomorphism, and its inverse is the $L$-set morphism $(B,A,f'^{-1})$.
\end{proposition}
\begin{proof}
    Let $f'$ be a bijection and $A(x)=B(f'(x))$ for every $x\in X$. $f'$ being a bijection yields the existence of a unique $y\in Y$ such that $y=f'(x)$ and therefore $A(f'^{-1}(y))=B(f'\circ f'^{-1}(y))= B(id_Y(y))=B(y)$ for all $y\in Y$. Therefore $f'^{-1}$ is admissible for $B,A$. Furthermore, $f'^{-1}\circ f'=id_X$, $f'\circ f'^{-1}=id_Y$, $A((f'^{-1}\circ f')(x))=A(id_X(x))= A(x)$, and $B((f'\circ f'^{-1})(y))=B(id_Y(y))= B(y)$. Therefore $f^{-1}:=(B,A,f'^{-1})$ is a two-sided inverse for $f$, which is, therefore an isomorphism.
\end{proof}

Therefore by Fact \ref{lset_fact}.3, and Propositions \ref{iso_char_1} and \ref{iso_char_2} we have that:
\begin{corollary}
    $f:A\rightarrow B$ in $Set(L)$ is an isomorphism \emph{iff} its carrier $f'$ is a bijection \emph{and} $A(x)=B(f'(x))$ for all $x\in X$.
\end{corollary}

Therefore, in order to completely characterize the isomorphisms in $L$-set and their relation to set isomorphisms the only remaining question is if there are admissible bijections such that the equality does not hold. We will do this by constructing an example.

\begin{proposition}\label{unbalanced}
For any non-trivial lattice\footnote{For $L=\{*\}$, $Set(L)\cong Set$, which is balanced.} $L$, $Set(L)$ is not a balanced category.    
\end{proposition}
\begin{proof}
    By Fact \ref{lset_fact}.2 an admissible set bijection yields an $L$-set arrow that is mono and epi. Let $X=\{x_1,x_2,x_3,...\}$, $Y=\{y_1,y_2,y_3,...\}$ and the function $f':X\rightarrow Y$ that maps $x_n\mapsto y_n$ for every $n\in\mathbb{N}$. Also let two $L$-sets $A:X\rightarrow L$ and $B:Y\rightarrow L$ that are constant, i.e. $A(x)=l_1$ for every $x\in X$ and $B(y)=l_2$ for every $y\in Y$, and also $l_1<_Ll_2$. Obviously, $f:(A,B,f')$ is an $L$-set morphism as $A(x_n)=l_1<_L l_2=B(y_n)=B(f'(x_n))$ for every $x_n\in X$. However, for the same reason (i.e. $<_L$ being strict) $f$ is not an isomorphism. Therefore $f$ is an $L$-set monomorphism and epimorphism but not isomorphism.
\end{proof}

In the example above we can (equivalently) see that there can be no $L$-set morphism $B\rightarrow A$, and therefore no available candidate to be $f^{-1}$. More generally, any set bijection $X\rightarrow Y$ that is admissible for some $A,B$ but is not an isomorphism, has some $x_0\in X$ for which the condition of $L$-set morphisms holds for strict $<_L$. That implies that for $y_0=f(x_0)$ there can be no function that maps $y_0$ back to $x_0$ that is admissible for $B,A$. Therefore its inverse is also not admissible.

\begin{corollary}
    Let a bijection $f':X\rightarrow Y$ be admissible for some $A,B$. Then its inverse $f'^{-1}$ is admissible for $B,A$ iff $f$ is an isomorphism.
\end{corollary}

\section{Inclusion systems in the category of $L-$sets}

From this section on we will generally consider $L$ to be a complete lattice. The two exceptions to this will be the trivial inclusion system (which exists for all $L$), and a small inquiry on what happens when $L$ is an arbitrary partial order, at the end of the present section. The reason we do this is that we need the meets and joins of arbitrary subsets of an $L$-set to be defined properly, and not because we use the more interesting properties that $Set(L)$ has for different structures of $L$. For the same reason, every result we state in this section also holds for $FinSet(L)$ where $FinSet$ is the category of finite sets and $L$ is a (not necessarily complete) bounded lattice.

$Set$ is an inclusive category with both the trivial inclusion system and the epi-inclusion system. The trivial inclusion system is one where abstract inclusions are identities, abstract surjections are all arrows, and factorizations are $f=id_{cod(f)}\circ f$. The epi-inclusion system is the one where abstract inclusions are set inclusions and abstract surjections are set epimorphisms. In order to construct inclusion systems over $Set(L)$ we will consider those inclusion systems on the carrier sets.
\begin{fact}
    $Set(L)$ has a trivial inclusion system of $\mathcal{I}$ the class of identities and $\mathcal{E}$ all arrows. 
\end{fact}

This holds trivially in any category, and can be verified easily.

\begin{flushleft}
\textbf{Non trivial systems in $Set(L)$}
\end{flushleft}
As for the non-trivial case, there is a methodology (by \cite{wis1}) for constructing inclusion systems a category through a faithful functor to a category that has a known inclusion system. In order to prove that an inclusion system for $L$-set exists, we first inquire on the constraints its existence would imply. Those constraints delineate the possible $L$-sets through which an arrow can be factorized through and underline two possible situations that seem natural for the setting. Those two possible situations for the image are then proven to correspond to morphisms that construct the \emph{strong/closed} inclusion systems on $Set(L)$. \par
Let two $L$-sets $A:X\rightarrow L, C:Z\rightarrow L$ and the $L$-set morphism between them $f:A\rightarrow C$, corresponding to the function $f':X\rightarrow Z$ between the carrier sets. The existence of a non-trivial inclusion system on $Set$ implies that $f'$ has a unique factorization $f'=i'\circ e'$, $i'$ being a set-theoretic inclusion and $e'$ being a set-theoretic surjection. Let $Y=cod(e')=dom(i')$. The non-trivial inclusion system on $Set$ defines the carrier set of the $f-image$ of $A$ in a factorization if it exists, therefore we are to determine the appropriate $B:Y\rightarrow L$. $Set(L)$ morphisms imply the following conditions: $A(x)\leq_L C(f'(x))$, $A(x)\leq_L B(e'(x))$, $\forall x\in X$ and $B(y)\leq C(i'(y))$, $\forall y\in Y$. The above imply that:
\begin{enumerate}
    \item For every $y\in Y$, $A(x)\leq_L B(e'(x))$ implies $A(x)\leq_L B(y),\, x\in e'^{-1}(y)$, ie. $\bigvee_{e'(x)=y}A(x) \leq_L B(y)$
    \item For every $y\in Y$, $B(y)\leq_L C(i'(y))$ and $f'=i'\circ e'$ implies $B(y)\leq_L C(f'(x)), \, x\in e'^{-1}(y)$, ie. $B(y)\leq_L \bigwedge_{e'(x)=y} C(f'(x))$ 
\end{enumerate}
Thus, we may have varying possible systems that, for each factorization, each corresponding $B:Y\rightarrow L$ has varying possible values for varying elements of $X$, such that $\bigvee_{e'(x)=y}A(x) \leq_L B(y)\leq_L \bigwedge_{e'(x)=y} C(f'(x))$.

\begin{lemma}\label{lem1}
    For any non-trivial inclusion system in $Set(L)$, over the epi-inclusion inclusion system in $Set$, every $L$-set morphism $f:A\rightarrow C$ is factorized through an $L$-set $B:Y\rightarrow L$ such that $Y$ is the image of the factorization $f'=i'\circ e'$ of the carrier function, and  $\bigvee_{e'(x)=y}A(x) \leq_L B(y)\leq_L \bigwedge_{e'(x)=y} C(f'(x))$.
\end{lemma}
However given that $i'$ is a set inclusion, and therefore an injective function $C(f'(x))$ has the same value for any $x$ in the $e'-$preimage of $y$. Therefore $B(y)\leq_L \bigwedge_{e'(x)=y} C(f'(x))$ can be written also as $B(y)\leq_L C(i'(y))$ without loss of generality.

Obviously not any point-wise choice of $B(y)$ (it has to be a "choice"\footnote{not implying AC, by choice we mean hom-sets of $\mathcal{I}$ being a singleton} for $\mathcal{I}$ being a partial order) is an inclusion system, as many such "choices" are unfit (i.e. they do not produce partial orders or they do not adhere to the $L$-set rule $A(x)\leq_LB(f'(x))$ in composition). However the spectrum of possible values for $B(y)$ implies two obvious choices, which we name \emph{minimal} and \emph{maximal}, regarding the possible pointwise values of the possible $B:Y\rightarrow L$.
\begin{definition}
    \textbf{The minimal and maximal non-trivial factorizations on $Set(L)$.} Let $A:X\rightarrow L, C:Z\rightarrow L$ and $f:A\rightarrow C$, $f':X\rightarrow Z$ as above. Let a non-trivial factorization $f=i\circ e$ where $i,e$ are $L$-set morphisms over the functions $i',e'$ and the $L$-set $B:f(X)\rightarrow L$. If $B$ is defined as $B(y)=
    \bigvee_{e'(x)=y}A(x)$ the factorization is called \emph{Minimal}. If $B$ is defined as $B(y)=\bigwedge_{e'(x)=y} C(f'(x))$ the factorization is called \emph{Maximal}.
\end{definition}

\begin{flushleft}
\textbf{Proving that the Minimal and Maximal Factorizations yield Inclusion Systems}
\end{flushleft}

Rosu/Cazanescu \cite{wis1} have described a method of constructing inclusion systems for categories, using a faithful functor to a category with an already existing inclusion system. This method is, locally, an abstraction of the categorical definitions of initial and final topologies constructed through continuous maps, and is described as follows:
\begin{enumerate}
    \item Find a suitable functor $\mathcal{U}$ from the category we want to construct an inclusion system to an inclusive category\footnote{By inclusive category we imply a category that has an inclusion system \emph{other that the trivial one}.}. By \emph{suitable}, we demand a faithful functor such that any isomorphism that this functor maps to an identity, is always an automorphism. Usually, this functor is the forgetful functor to $Set$. The existence of such a functor is proven in \cite{wis1} to "reflect" the structure of the abstract inclusion collection of arrows - i.e. the pre-images of the abstract inclusion collection, is itself a wide subcategory, a partial order, and self-left-cancelable.
    \item Recognize the so-called $\mathcal{U-}initial$ and $\mathcal{U-}final$ morphisms in the original category. The $\mathcal{U-}initial$ morphisms that are pre-images of $\mathcal{I}_{cod(\mathcal{U})}$ define an inclusion system in $dom(\mathcal{U})$ called \emph{closed}. The $\mathcal{U-}final$ morphisms define the arrow family $\mathcal{E}$ for an inclusion system in $dom(\mathcal{U-})$ called \emph{strong}. 
    \item The claim that identifying $\mathcal{U-}initial$ (corr. $\mathcal{U-}final$) morphisms proves, by construction, the existence of an inclusion system is proven in \cite{wis1}, and therefore we need not prove it again.
\end{enumerate}\par
First of all, we will find a suitable functor, i.e a faithful functor to a category that has a known inclusion system, for which isomorphisms that are mapped to identities are themselves identities. The natural candidate for a suitable functor is the forgetful functor to $Set$. An even stronger result (regarding the $\mathcal{U}-$inital part of our study) is given in~\cite{frascella}, namely that $Set(L)$ equipped with the forgetful functor is topological over $Set$ if and only if $L$ is a complete lattice. Topologicality of a category equipped with a functor over another category, is a categorical way of generalizing the construction of initial and final topologies (in a global manner, contrasting to the local one we use). This result implies that the forgetful functor is very well behaved, especially regarding initial lifts, not only of morphisms, but of structured sources.
\begin{lemma}\label{suitable}
    The forgetful functor $\mathcal{U}:Set(L)\rightarrow Set$ is a suitable functor, in regards to the construction of closed and strong inclusion systems in $Set(L)$.
\end{lemma}
\begin{proof}
  Let the forgetful functor $\mathcal{U}:Set(L)\rightarrow Set$, that maps each $L$-set to its carrier set, and each $L$-set morphism to the underlying carrier set function. We prove that $\mathcal{U}$ is faithful. Let $f_1,f_2:A\rightarrow B$ with $f_1',f_2':X\rightarrow Y$. Let $f_1'=f_2'$ therefore $f_1'(x)=f_2'(x) =y$ for every $x\in X$. Therefore, for every $x\in X$ it holds that $B(f'_1(x))= B(f'_2(x))$ because they are both equal to $B(y)$. Therefore $f_1=f_2$.\par
  Let $t:A\rightarrow B$ be an isomorphism such that $\mathcal{U}(t)=id_X$ for some set $X$. Therefore $A,B$ have the same carrier set $X$. $t$ is an isomorphism, therefore it is invertible, with $\mathcal{U}(t^{-1})=id_X$. For $t$ being an $L$-set morphism it has to hold that $A(x)\leq_L B(t'(x))$ and for $t^{-1}$ it must hold that $B(x)\leq_L A(t'^{-1}(x))$ by the carrier functions of $t',t'^{-1}$ being the identities, it holds that $A(x)\leq_L B(x)$ and $B(x)\leq_L A(x)$, therefore $A(x)=B(x)$ for all $x\in X$. Therefore $A=B$ and $t=id_A$.
\end{proof}

The next step is identifying initial and final morphisms. The minimal and maximal factorizations, i.e. the objects we recognized as having some interest in regards to the conceptual framework internal to the theory of $L$-sets, are natural candidates. The conceptual question that follows is if those notions are concrete instances of the more abstract categorical concepts of $\mathcal{U}-initial$ and $\mathcal{U-}final$ morphisms. One has to be cautious - the notions of initiality and finality when considering categories defined by order relations correspond to minimal and maximal elements of the order. However one has to inquire "minimal/maximal in regards to which other objects?". The minimality/maximality of the condition in Lemma \ref{lem1} is not the one corresponding to the definitions of $\mathcal{U}-initial$ and $\mathcal{U-}final$ morphisms. \emph{Initiality} is a property of arrows in $\mathcal{I}$, and refers to the initial arrow in a class with the same codomain with the factorized arrow. Therefore it seems to correspond with the arrows related to \emph{maximal factorizations}. Dually \emph{finality} is a property of arrows in $\mathcal{E}$ and refers to the final arrow in a class with the same domain with the factorized arrow. Therefore it seems to correspond with the arrows related to \emph{minimal factorizations}.

\begin{proposition}\label{final}
    Given the minimal factorizations for every morphism in $Set(L)$ and the forgetful functor $\mathcal{U}:Set(L)\rightarrow Set$, the $\mathcal{U-}$final morphisms are exactly the morphisms $e:A\rightarrow B$ such that for any $y$ in the carrier set of $B$, $B(y)=\bigvee_{e'(x)=y}A(x)$.
\end{proposition}
\begin{proof}
    First we prove that every $e$ in a minimal factorization is a $\mathcal{U}-$final morphism. Let the morphism $e:A\rightarrow B$ for $A:X\rightarrow L$ and $B:Y\rightarrow L$ such that $B(f'(x))= \bigvee_{e'(x)=y}A(x)$. Then $e$ is $\mathcal{U-}$final if for each function $h':Y\rightarrow \mathcal{U}(C)$ such that $h'\circ e'$ is the $\mathcal{U}-$image of an arrow $f:A\rightarrow C$ in $Set(L)$ there exists some $h:B\rightarrow C$ such that $\mathcal{U}(h)=h'$. Let a function $h':Y\rightarrow \mathcal{U}(C)$ and an arrow $f:A\rightarrow C$ as above. We will show $h$ exists. $\mathcal{U}(h)=h'$ means exactly that $h$ is an $L$-set morphism $B\rightarrow C$ with carrier $h':Y\rightarrow \mathcal{U}(C)$. For $h$ to exist it must also satisfy the condition that $B(y)\leq_L C(h(y))$. However, by the definition of $f$ and $f' = h'\circ e'$, $C(f(x))=C(h(y))$. By Lemma \ref{lem1} it holds that $B(y) = \bigvee_{e'(x)=y}A(x)\leq_L C(f(x))= C(h(y))$. Therefore $h$ exists and is an arrow of $Set(L)$.\par
    
    Now let a morphism $e_0:A\rightarrow D$ such that $\mathcal{U}(e_0)=e'$ (and therefore $\mathcal{U}(D)=Y$) but $D$ is such that $e_0$ is not in a minimal factorization. Therefore there must be some $y_0$ such that $\bigvee_{e'(x)=y_0}A(x)<_L D(y_0)$. We will prove that $e_0$ is not $\mathcal{U-}$final. Take the $B:Y\rightarrow L$ defined as the minimal factorization above, and consider $id_Y$. Trivially $e'=id_Y\circ e'$ in $Set$, and for $e:A\rightarrow B$, $\mathcal{U}(e)=e'$. If $e_0$ is $\mathcal{U}$-final, then there should be some $h:D\rightarrow B$, such that $\mathcal{U}(h)=id_Y$. However at that $y_0$ we let above $B(y_0)=\bigvee_{e'(x)=y_0}A(x)<_L D(y_0)$, and $id_Y$ is not admissible for $D,B$. Therefore such an $h$ does not exist.
\end{proof}

The strong inclusion system over any category $\mathcal{C}$ can be constructed with a suitable $\mathcal{U:C\rightarrow D}$ when for any arrow in $\mathcal{D}$ there exists a $\mathcal{U-}$final pre-image of it. The abstract surjections of $\mathcal{C}$ are the $\mathcal{U-}$final morphisms and the abstract inclsions of $\mathcal{C}$ are the $\mathcal{U-}$final pre-images of abstract inclsions of $\mathcal{D}$. \cite{wis1}

\begin{fact}
    For any function $f:X\rightarrow Y$ and $L$-set $A:X\rightarrow L$ there exists a $\mathcal{U}-$final $L$-set morphism $e:A\rightarrow B$ such that $\mathcal{U}(e)=f$. It is exactly the $L$-set morphism with $f$ as a carrier and $B:Y\rightarrow L$ with $B(y):=\bigvee_{f(x)=y}A(x)$ as codomain.
\end{fact}

\begin{corollary}\label{strong}
    The \emph{strong} inclusion system for $Set(L)$ has as abstract inclusions all the $L$-set morphisms with a set inclusion as a carrier. i.e. . Its abstract surjections are all $L$-set morphisms that have a surjective function as a carrier, and their codomain is an $L$-set that maps each element to the maximal value of all the values of the elements mapped to them by the carrier. i.e. $\mathcal{I}_{str}=\{i\in Set(L)|\; \mathcal{U}(i) \text{ set inclusion}\}$ and $\mathcal{E}_{str}=\{e:A\rightarrow B\in Set(L)|\;\mathcal{U}(e)\text{ surjection \& }B(y)=\bigvee_{\mathcal{U}(e)(x)=y}A(x)\}$. Every arrow $f$ is factorized through the $L$-set $B(y)=\bigvee_{e'(x)=y}A(x)$ where $e'$ is the surjection in the set-factorization of the carrier of $f$. 
\end{corollary}

\begin{proposition}
    $\mathcal{I}_{str}$ is a subcategory of \emph{strong inclusions} of $Set(L)$.
\end{proposition}

\begin{proof}
    $Set(L)$ when $L$ is a complete lattice is complete and cocomplete \cite{goguenphd}\footnote{\cite{goguenphd} Theorem 28}. Let two $L$-sets $A:X\rightarrow L$ and $B:Y\rightarrow L$. Their intersection (resp. union) is their $\mathcal{I}_{str}-$product (resp. $\mathcal{I}_{str}-$coproduct). $A\vee_\mathcal{I} B:= X\cup Y\rightarrow L$ with $(A\vee_\mathcal{I}B)(z)=A(z)\vee_L B(z)$ for all $z\in X\cap Y$, or $A(z)$ if $z\not\in Y$ (respectively $B(z)$ if $z\not\in X$). This is well defined as $Set(L)$ has an initial object and $L$ as a complete lattice has a bottom element. $A\wedge_\mathcal{I}B:= X\cap Y\rightarrow L$ with $(A\wedge_\mathcal{I}B)(z) = A(z)\wedge_L B(z)$ for all $z\in X\cap Y$. The inclusions between those are the $L$-set morphisms with the set inclusions as carriers, which are obviously admissible in their respective hom-sets. We need to show that$A\vee_\mathcal{I}B$ is the $Set(L)$-pushout of $A\wedge_\mathcal{I}B$. \par
    It is easy to check that $(A\hookrightarrow A\vee_\mathcal{I}B)\circ (A\wedge_\mathcal{I}B\hookrightarrow A) = (B\hookrightarrow A\vee_\mathcal{I}B)\circ (A\wedge_\mathcal{I}B\hookrightarrow B)$ by $L$-set inclusions being unique for each homset and the carriers being all set inclusions. 
    
    Now, let another $L$-set $D:W\rightarrow L$ with arrows $A\rightarrow D,\, B\rightarrow D$ such that $(A\rightarrow D)\circ (A\wedge_\mathcal{I} B\hookrightarrow A) = (B\rightarrow D)\circ (A\wedge_\mathcal{I} B\hookrightarrow B)$, i.e a cocone for the span $A\hookleftarrow A\wedge_\mathcal{I}B\hookrightarrow B$. The commutativity implies that their carrier maps (let $f'$ be the carrier on $f:A\rightarrow D$, an $g'$ the carrier on $g:B\rightarrow D$) agree on the elements of $X\cap Y$. Therefore, a function $h':X\cup Y\rightarrow W$ such that $h'(z)=f'(z)$ for $z\in X$ and $h'(z)=g'(z)$ for $z\in Y$, is well defined.
    
    However for $z\in X\setminus Y$, $(A\vee_\mathcal{I}B)(z)=A(z)\leq_L D(f'(z)) = D(h'(z))$ by $f'$ being admissible. Similarly for $z\in Y\setminus X$, $(A\vee_\mathcal{I}B)(z)=B(z)\leq_L D(g'(z)) = D(h'(z))$ by $g'$ being admissible. For $z\in X\cap Y$, $A(z)\leq_L D(f'(z)) = D(h'(z))$ and $B(z)\leq_L D(g'(z)) =D(h'(z))$ imply $(A\vee_\mathcal{I}B)(z) =A(z)\vee_LB(z)\leq D(h'(z))$. Therefore $h'$ is admissible for $A\vee_\mathcal{I} B, D$.

    Finally this $L$-set morphism is unique: any other $L$-set morphism $h_0:A\vee_\mathcal{I}B\rightarrow D$ for which $f = h_0\circ(A\hookrightarrow A\vee_\mathcal{I}B)$ and $g = h_0\circ(B\hookrightarrow A\vee_\mathcal{I}B)$. However, this implies that the carrier $h_0'$ is completely defined by the two commuting triangles as $h_{0_{|X}}'=f'$ and $h_{0_{|Y}}'=g'$, and thus $h_0'=h'$.
    
\end{proof}

\begin{proposition}\label{initial}
    Given the maximal factorizations for every morphism in $Set(L)$ and the forgetful functor $\mathcal{U}:Set(L)\rightarrow Set$, the $\mathcal{U-}$initial morphisms are exactly the morphisms $i:B\rightarrow C$ such that for any $y$ in the carrier set of $B$, $B(y)=\bigwedge_{e'(x)=y}C(f'(x))$.
\end{proposition}

\begin{proof}
    First we prove that every $i$ in a maximal factorization is a $\mathcal{U-}$initial morphism. Let $i:B\rightarrow C$ an $L$-set morphism over $B:Y\rightarrow L$ and $C:Z\rightarrow L$ and its carrier function $i'$ such that for $B$ it holds that $B(y) =C(i'(y))$ for every $y$.\footnote{We use this expression for $B(y)$ in order to eliminate any correlation to $e$ - in essence, for a given $C$, $i$ is determined by its domain $B$, which is chosen as the $L$-set over $Y$ with the maximal values on the elements of $y$ that allow for an $L$-set morphism to $C$.} Then $i$ is $\mathcal{U-} $initial if for each function $h':X\rightarrow Y$ such that $i'\circ h'=\mathcal{U}(f)$ for some $f:A\rightarrow C$, there exists some $L$-set morphism $h:A\rightarrow B$ such that $\mathcal{U}(h)=h'$. For $h:A\rightarrow B$ to be an $L$-set morphism it must hold that $A(x)\leq_L B(h'(x))$ for all $x\in X$. For $i$ it holds that $B(y)=C(i'(y))$, therefore for every $x\in X$ such that $h'(x)=y$ it holds that $B(h'(x)) = C(i'\circ h' (x))$. By $\mathcal{U}(f)=i'\circ h'$ this yields $B(h'(x)) = C(\mathcal{U}(f)(x))$. However, by hypothesis $f$ is an $L$-set morphism therefore it holds that $A(x)\leq_L C(\mathcal{U}(f)(x))$ for all $x\in X$, and therefore $A(x)\leq_L B(h'(x))$. Thus $h$ is an $L$-set morphism.\par
    The proof that every $\mathcal{U-}$initial morphism is in a maximal factorization is similar to the proof of Proposition \ref{final}. We let an $i_0:D\rightarrow C$ with carrier $i':Y\rightarrow Z$ such that there exists some $y_0\in Y$ where $D(y_0)<_L C(i'(y_0))$, i.e is not maximal. There exists an $L$-set morphism $f:A'\rightarrow C$ for some $L$-set $A':X\rightarrow L$ such that $A'(x_0)=C(f'(x_0))$ for some $x_0\in X$ such that $h'(x_0)=y_0$. By $i_0$ being an $L$-set morphism this yields $D(h'(x_0))=D(y_0)<_L C(i'(y_0))=C(f'(x_0)) = A'(x_0)$, and therefore there is no $L$-set morphism $h:A'\rightarrow D$ with carrier $h'$, and thus $h_0$ is not $\mathcal{U-}$initial.
\end{proof}

The closed inclusion system over any category $\mathcal{C}$ can be constructed with a suitable $\mathcal{U:C\rightarrow D}$ when for any arrow in $\mathcal{D}$ there exists a $\mathcal{U}-$initial pre-image of it. The abstract inclusions of $\mathcal{C}$ are the $\mathcal{U}-$initial pre-images of abstract inclusions of $\mathcal{D}$ and the abstract surjections of $\mathcal{C}$ are the $\mathcal{U-}$final pre-images of abstract surjections of $\mathcal{D}$. \cite{wis1} 
\begin{fact}
    For any function $f:Y\rightarrow \mathcal{U(C)}$ there exists a $\mathcal{U-}initial$ $L$-set morphism $i:B\rightarrow C$ with $\mathcal{U}(B)=Y$ such that $\mathcal{U}(i)=f$. It is exactly the $L$-set morphism with $f$ as a carrier and $B:Y\rightarrow L$ with $B(y):= C(f(y))$ as domain.
\end{fact}
Therefore

\begin{corollary}
    The \emph{closed} inclusion system for $Set(L)$ has abstract inclusions the $L$-set morphisms with a set inclusion as a carrier and whose domain is an $L$-set that maps the elements of the carrier, to the same values that the codomain maps its carrier's images (i.e. the maximal $L$-set that can be mapped on the codomain through an $L$-set morphism over the carrier $i'$). Those include the $L$-set isomorphisms over set inclusions. Its abstract surjections are all $L$-set morphisms that have a surjective function as a carrier. i.e. $\mathcal{I}_{cl}=\{i\in Set(L)|\; \mathcal{U}(i) \text{ set inclusion \& }B(y)=C(i'(y))\}$ and $\mathcal{E}_{cl}=\{e:A\rightarrow B\in Set(L)|\;\mathcal{U}(e)\text{ surjection }\}$. Every $f$ in $Set(L)$ is factorized through the $L$-set $B(y)=\bigwedge_{e'(x)=y} C(f'(x))$, where $e'$ is the surjection of its carrier set-factorization.
\end{corollary}

Finally, remember that the epimorphisms of $Set(L)$ are just the $L$-set morphisms whose carrier is a surjective function:

\begin{fact}
    Both the strong and closed inclusion systems of $Set(L)$ are epi inclusion systems.
\end{fact}

Finally, we need an important distinction in terminology, regarding \emph{subobject}. In inclusion systems, given an inclusion $A\hookrightarrow B$, $A$ is called the subobject of $B$. In category theory in general, there is the notion of (\emph{categorical} or \emph{mono}) subobject referring to classes of monics with a common codomain and isomorphic domains. The two notions are closely related and both are abstractions of subset inclusion. In section 3 we will refer to the second case as subobject, in sections 4 and 5 we will refer to the inclusion subobject, unless stated otherwise. As for the first case, what we can conclude for this section is that it is the "natural" combination of the notion of subobject in the category of sets and in a lattice viewed as a category, in the strong case. In the closed case, it is as expected stricter, and (in a sense) partitions the category in smaller "sub-systems", the ones with the same $L$-degrees.

Regarding already existing literature, an important conclusion is that the categoric construction of inclusion systems from~\cite{wis1} ends up in results similar to the prior work of Stout for subobject structures in $Set(L)$~\cite{stout92,stout95}. Stout, based on the observation that the notion of (categorical) subobject applies to both the subset structure and the lattice valuation structure, i.e. both to objects that have the same carrier but have lower degrees, and to objects whose carrier is a subset but have the same degree defines two types of subobjects (in the categorical sense). One is called \emph{unbalanced} and their canonical representatives coincide with elements of our $\mathcal{I}_{str}$ that have identity functions as carriers. The other is called \emph{strong} and their canonical representatives coincide with the elements of our $\mathcal{I}_{cl}$. While not constructing inclusion systems, Stout also notes the importance of $L-$sets that whose degrees are joins of fibers over the carrier, as the object-value for the left-adjoint to the functor $\mathcal{U}(A)\rightarrow Set(L)/A$. This is a major indicator of naturality for the construction of~\cite{wis1}. Furthermore, it is direct, that for any $i\in \mathcal{I}_{str}$ there is a factorization as a strong (in the sense of Stout) mono after an unbalanced one.

It is worth noting that~\cite{castelnovo} utilizes the forgetful functor from essentially the same category of fuzzy sets (albeit requiring $L$ to be a frame) in a similar manner but for other ends. However, in doing this, the authors reach interesting factorization results identifying the same class $\mathcal{E}_{cl}$ as a class of a proper factorization system, while the other (of all strong monomorphisms) has canonical representatives in $\mathcal{I}_{cl}$. It could be supported that the factorization system from~\cite{castelnovo} is the canonically corresponding factorization system to the closed inclusion system in $Set(L)$. The main differences in our work is the method we use to obtain this structure, and that we actually define an inclusion system rather than a proper factorization system.

\smallbreak

\begin{flushleft}
\textbf{Inclusion systems when $L$ is not a complete lattice}
\end{flushleft}
It is obvious that in more general cases (where $L$ is not necessarily a complete lattice) the construction of minimal and maximal factorizations are not available, as the meets and joins of the -possibly infinite- preimages of carrier elements are not guaranteed to exist. For the same reason $\mathcal{E}_{str}$ cannot be defined. However the definition of the closed inclusion system is not dependent on $L$ being a complete lattice, and therefore we inquire on whether it is an inclusion system in the most general case where $L$ is a partial order.

\begin{proposition}
     $\mathcal{I}_{cl},\mathcal{E}_{cl}$ as defined for $Set(L)$ with $L$ a complete lattice is also an inclusion system for $Set(L)$, with $L$ a partial order.
\end{proposition}

\begin{proof}
Let a set inclusion $i':X\hookrightarrow Y$, and all their $L$-sets $\{A_j\}_{j\in J},\{B_k\}_{k\in K}$. Then partition $\{B_k\}_{k\in K}$ by their restriction to $X$, i.e. $[B]_{A_j}=\{B_k\,|\: B_{k|X}=A_j\}$. It is trivial that this is a partition of $\{B_k\}_{k\in K}$. For each pair $(A_{j_0},B)$ where $B\in [B]_{A_{j_0}}$ the $L$-set morphism $i:(A_{j_0},B,i')$ is such that $A_{j_0}(x)=B(i'(x))$ for all $x\in X$ and is the only such morphism in $hom_{Set(L)}(A_{j_0},B)$ such that its carrier is a set inclusion. Therefore $\mathcal{I}_{cl}$ is a preorder. Also, by the set inclusions being a wide subcategory of $Set$ (see the epi-inclusion inclusion system of $Set$), the previous argument also implies $|\mathcal{I}_{cl}|=|Set(L)|$.  

Let two arrows $i:A\rightarrow B$ and $j:B\rightarrow A$ both in $\mathcal{I}_{cl}$, which means $i',j'$ are both set inclusions between the corresponding carrier sets $X,Y$. By the inclusion system of set, we have $X=Y$ and $i'=j'=id_X$. Furthermore, by $i,j$ being $L$-set morphisms this implies $A(x)\leq_L B(i'(x)) = B(id_X(x))=B(x)$ and $B(x)\leq_L A(j'(x)) =A(id_X(x)) =A(x)$, i.e. $A(x)=B(x)$ for every $x\in X$. Therefore $A=B$ and $\mathcal{I}_{cl}$ is a partial order.

Let $f:A\rightarrow B,\, i:B\rightarrow C\, \in Set(L)$ and $\mathcal{U}(A)=X,\, \mathcal{U}(B)=Y,\, \mathcal{U}(C)=Z$. Also let $i\in \mathcal{I}_{cl}$ and $i\circ f\in \mathcal{I}_{cl}$.
$i',i'\circ f'$ are set inclusions and by left cancellation in the inclusion system of $Set$ we have that $f'$ is also a set inclusion. $i, i\circ f\in\mathcal{I}_{cl}$ implies that $B(y)=C(i'(y))$ for all $y\in Y$ and $A(x)=C((i'\circ f')(x))$ for all $x\in X$. Replacing the first into the second, for $y=f'(x)$ we get $A(x)=B(f'(x))$ for all $x\in X$. Therefore $f\in\mathcal{I}_{cl}$ and $\mathcal{I}_{cl}$ is $\mathcal{I}_{cl}-$left cancelable.

As for the existence of a factorization let $f:A\rightarrow C$ an $L$-set morphism, $A:X\rightarrow L$ and $C:Z\rightarrow L$. Its carrier $f'$ has a factorization on the inclusion system of set, let it be $f'=i'\circ e'$ and the image of factorization be $Y$. Let $B:Y\rightarrow L$ be defined by $B(y)=C(y)$ for all $y\in Y\subseteq Z$. Therefore $i'$ is admissible for $B,C$ and there is an $L$-set morphism $i:(B,C,i')$ such that $i\in \mathcal{I}_{cl}$. We need to find an $e:(A,B,e')$ such that $f=i\circ e$. We know that $e'$ is surjective from the inclusion system of set. Also, $f$ implies, for all $x\in X$ that $A(x)\leq_L C(f'(x))$ which in turn, by the factorization of f' and the definition of $i$ yields $C(f'(x)) = C(i'(e'(x))) = B(e'(x))$. Therefore $e$ as defined above commutes the $f=i\circ e$ and the only premiss is that $e'$ is a surjection, i.e. $e\in \mathcal{E}_{cl}$.
\end{proof}

As a side note regarding the discussion on the results of~\cite{frascella} mentioned before Lemma~\ref{suitable}, one can see that as expected the existence of the close inclusion system in $Set(L)$ is a weaker condition than $Set(L)$ with the forgetful functor being a topological construct.

\section{Subobjects}
An important notion when studying inclusion systems is the one of the \emph{categorical subobject}. Inclusions are shown \cite{wis1} to be an \emph{"independent system of representatives for subobjects" of a category.} Especially it is important to be able to find a complete system of representatives. If one has such a system, interesting insights on the relation with regular epimorphisms and induced factorization systems follow.

\emph{Categorical (or mono) subobjects} are the equivalence classes of monics of a category with a fixed codomain $A$, defined by the equivalence relation $\cong_A$ defined as $m:B\rightarrow A\,\cong_A m':B'\rightarrow A$ if there is some isomorphism $j:B\rightarrow B'$ such that $m=m'\circ j$.

Every (categorical/mono) subobject can contain at most one inclusion \cite{wis1}. We can verify this by considering $f_1:A\rightarrow C,\, f_2:B\rightarrow C$ being $L$-set inclusions, and $j: A\cong B$ an isomorphism such that $f_2\circ j=f_1$. In either strong or closed inclusion systems this implies that $f_1',f_2'$ are set inclusions, and therefore $f_1'(x)=x$ for all $x\in X$ the carrier of $A$ and $f_2(y)=y$ for all $y\in Y$ the carrier of $B$. Therefore $C=cod(f_1)=cod(f_2)$ has a carrier set that is a superset of $X\cup Y$. However, $f_2\circ j= f_1$ implies $(f_2'\circ j')(x)=f_1'(x)$ for all $x\in X$ for the carriers. This, by $f_1',f_2'$ being set inclusions yields that $j'(x)=x$, and by $j'$ being a bijection implies $j'=id_X$. However $j$ is an $L$-set isomorphism, and thus $A(x)=B(j'(x))=B(x)$. Thus $A=B$, and $f_1=f_2$.

If, for a given inclusion system, every categorical subobject contains an inclusion, then this inclusion system is called \emph{complete}. An inclusion system is complete if and only if every monic in its abstract surjections is an isomorphism \cite{wis1}. 

\begin{proposition}
    The strong inclusion system in $Set(L)$ is complete.
\end{proposition}
\begin{proof}
 Let $f$ be monic and $f\in\mathcal{E}_{str}$. Those imply that $f'$ is a set bijection. Furthermore $f\in\mathcal{E}_{str}$ implies that $B(y)=\bigvee_{f'(x)=y}A(x)$. However $f'$ being injective implies that $f'^{-1}(y)$ is a singleton set for every $y\in Y$. Therefore the previous equality implies $B(f'(x))=A(x)$ and $f$ is an $L$-set isomorphism. Thus $\mathcal{I}_{str}$ is complete.
\end{proof}

This proposition is followed by many corollaries for the strong inclusion system. First, each monomorphism belongs to exactly one categorical subobject, as subobjects are equivalence classes of monomorphisms. Therefore any monomorphism can be factored through the (unique) inclusion of its subobject, and the isomorphism from its domain to the inclusion's domain. 

\begin{corollary}
    In the strong inclusion system, each $L$-set monomorphism is factored as an isomorphism and an inclusion.
\end{corollary}

\begin{corollary}
 $Set(L)$ has a(n orthogonal) factorization system $<\mathcal{E}_{str},\mathcal{M}ono>$, where $\mathcal{M}ono$ is the class of all $L$-set monomorphisms, equivalently of all $L$-set morphisms over an injective carrier. This factorization system is \emph{proper}.   
\end{corollary}

\begin{proof}
    Let $f\in Set(L)$. Its $<\mathcal{I}_{str},\mathcal{E}_{str}>$-factorization $f=i\circ e$ is trivially an $<\mathcal{E}_{str}, \mathcal{M}ono>$-factorization. Now let two $<\mathcal{E}_{str}, \mathcal{M}ono>$-factorizations $m\circ e=m'\circ e'$ and the $<\mathcal{I}_{str},\mathcal{E}_{str}>$-factorizations $m=i_m\circ e_m$, $m'=i_{m'}\circ e_{m'}$. Put together they yield $i_m\circ e_m\circ e= i_{m'}\circ e_{m'}\circ e'$. $\mathcal{E}$ is a category therefore $e_m\circ e, e_{m'}\circ e'\in \mathcal{E}$. Thus by uniqueness of $<\mathcal{I}_{str},\mathcal{E}_{str}>$-factorization $i_m=i_{m'}$. $m,m'\in \mathcal{M}ono$ and $i_m,i_{m'}\in \mathcal{I}_{str}\subseteq\mathcal{M}ono$ implies $e_m,e_{m'}$ are monics, and by completeness of $<\mathcal{I}_{str},\mathcal{E}_{str}>$ they are isomorphisms. Therefore there exists an isomorphism $is=e_{m'}^{-1}\circ e_m$ which yields $is\circ e = e'$ and $m'\circ is =m$. Therefore the $<\mathcal{E}_{str}, \mathcal{M}ono>$-factorization is unique up to isomorphism.\par
    Let another such isomorphism $is_0$ for which $is_0\circ e = e'$ and $m'\circ is_0 =m$. Therefore we have $m'\circ is_0= m$ and $m'\circ is =m$. However $m'\in \mathcal{M}ono$, therefore $m'\circ is_0= m'\circ is$ implies $is'=is$, therefore the $<\mathcal{E}_{str}, \mathcal{M}ono>$-factorization is unique up to \emph{unique} isomorphism.
    
    The factorization system being proper is trivial from its definition.
\end{proof}

Finally, a regular inclusion system is both an epi and complete inclusion system (the reverse does not always hold). Therefore it makes sense to check that relation, and inquire if the strong inclusion system on $Set(L)$ is regular. 

The strong inclusion system being regular is important as it shows that the $L$-set intuition of minimal factorizations has actual categorical meaning, and at the same time uncovers that the general method for constructing inclusion systems, instead of producing an unrelated construction, actually corresponds to a notion that has importance in $Set(L)$ itself. Furthermore, regular epimorphisms are a natural categorical abstraction of quotient maps, therefore it is both important that the general construction yields an inclusion system over quotients, and that, in discussing general definability and axiomatizability in the next section, we will be equiped with a construction (strong inclusion system) that is both an inclusion system (appropriately generalizing to categories the notion of subobject in the HSP theorem), and is the natural generalization of homomorphic images (as the most natural generalization of homomorphic images in HSP theorem are the regular epimorphisms).

In~\cite{solovyov2} there is a proof (Theorem 5.4) that the $L$-set morphisms with surjective carriers and joins of fibers as codomain values (i.e the morphisms we have found to constitute $\mathcal{E}_{str}$) are exactly the regular epimorphisms of $Set(L)$, for $L$ a complete lattice of more than one element. Instead of using this proof we provide an alternative using the lift from $Set$ through the forgetful functor.
\begin{theorem}\label{th1}
    The strong inclusion system of $Set(L)$ is a regular inclusion system, i.e. $\mathcal{E}_{str}$ contains only coequalizers. Furthermore, $\mathcal{E}_{str}$ contains exactly the regular epimorphisms of $Set(L)$.
\end{theorem} 
\begin{proof}
$\mathcal{E}_{str}\subseteq Epi_{Reg}$.
    In $Set$ every surjective function is a regular epimorphism, i.e. it is a coequalizer for some pair of parallel arrows (functions). Let a set epimorphism $f':Y\rightarrow Z$ be a coequalizer to $g_1',g_2':X\rightarrow Y$, therefore $f'(g_1'(x))=f'(g_2'(x))$ for all $x\in X$. Let $A,B$ be some $L$-sets over $X,Y$ such that $g_1',g_2'$ are admissible\footnote{Such an $A$ can be shown to exist, by example construction; Let $A(x):=B(g_1'(x))\land B(g_2'(x))$. It is direct that both $g_1',g_2'$ are admissible for $A,B$.} and let $g_1,g_2:A\rightarrow B$ be the $L$-set morphisms with them as carriers.
    
    We claim that $g_1,g_2$ have a coequalizer, and it is $f:B\rightarrow C$ such that $f'$ is its carrier and $C:Z\rightarrow L$ is defined as $C(z)=\bigvee_{f'(y)=z} B(y)$. $C((f'\circ g_1')(x))=C((f'\circ g_2')(x))$ is implied by the same equality for the carriers. The question is to prove that, out of all the $L$-set morphisms that $f'$ produces from $B$, $f$ is the initial. This is the same as choosing the minimal $L$-set $C_j$ with $Z$ as a carrier such that $f'$ is admissible for $B,C_j$. Let any $f_j,C_j$ as above, other than $f,C$. Because they have common carriers, in order to not be identical there has to be at least a $z_0\in Z$ such that $C(z_0)\neq C_j(z_0)$. Also for $f_j$ to be admissible it must hold for all $z\in Z$, and therefore for all $y\in f'^{-1}(z_0)$ that $B(y)\leq_L C_j(f'(y))$. Therefore, by $C(z_0)\neq C_j(z_0)$ it must hold that $C(f'(y))=\bigvee_{y\in f^{-1}(z_0)}B(y)<_L C_j(f'(y))$. Therefore $C<_L C_j$ and $q_j:C\rightarrow C_j$ is the unique arrow of its homset such that $\mathcal{U}(q_j)=id_Z$.
    
    \begin{tikzcd}
A \arrow[rr, "g_1", shift left] \arrow[rr, "g_2"', shift right] &  & B \arrow[rr, "f"] \arrow[rrd, "f_j"'] &  & C \arrow[d, "q_j"] \\
                                                                &  &                                       &  & C_j             
\end{tikzcd}

Now let an $L$-set $D:W\rightarrow L$ and an $L$-set morphism $h$ such that $h\circ g_1=h\circ g_2$. Therefore for the carriers it will hold that $h'(g_1'(x))=h'(g_2'(x))$. However by $f'$ being a coequalizer for $g_1',g_2'$ in $Set$ we know that there is a unique $p':Z\rightarrow W$ such that $p'\circ f' = h'$. What we need to show is that $p'$ is admissible for $C,D$.

\begin{tikzcd}
X \arrow[rr, "g_1'", shift left] \arrow[rr, "g_2'"', shift right] &  & Y \arrow[rr, "f'"] \arrow[rrdd, "h'"'] &  & Z \arrow[dd, "p'"] \\
                                                                  &  &                                        &  &                          \\
                                                                  &  &                                        &  & W                       
\end{tikzcd}

For every $z\in Z$, by $f\in\mathcal{E}_{str}$ we already have that $C(z)=\bigvee_{f'(y)=z}B(y)$. By $h$ being an $L$-set morphism, for all $y\in Y$ we have that $B(y)\leq_L D(h'(y))$. However $p'\circ f' =h'$ implies that $h'(y)=p'(f'(y)) =p'(z)$, and therefore $B(y)\leq_L D(p'(z))$ for all $y\in f'^{-1}(z)$. Taking the join over the $f'$-fiber yields $\bigvee_{f'(y)=z}B(y)\leq_L D(p'(z))$. Combine this with $C(z)=\bigvee_{f'(y)=z}B(y)$ to get $C(z)\leq_L D(p'(z))$ for all $z\in Z$, and therefore $p'$ is admissible. The uniqueness of $p$ for $C,D$ is guaranteed by the uniqueness of $p'$ for $Z,W$. Therefore $f$ is a coequalizer of $g_1,g_2$.

\smallbreak

$Epi_{Reg}\subseteq\mathcal{E}_{str}$. Let $f:(B,C,f':Y\rightarrow Z)$ be a regular epimorphism, which implies $f'$ is surjective. Also let a pair it is the coequalizer to: $g_1:(A,B,g_1':X\rightarrow Y),\,g_2:(A,B,g_2':X\rightarrow Y)$. Let $f\notin \mathcal{E}_{str}$, which is that there is some $z_0\in Z$ for which there is a $y_0\in f'^{-1}(z_0)$ such that $C(f'(y_0))\neq \bigvee_{y\in f'^{-1}(z_0)} B(y)$, which is (by the condition of $L$-set morphisms) $\bigvee_{y\in f'^{-1}(z_0)} B(y)\leq_L C(f'(y_0))$.

Let another $L$-set morphism $h:(B,C',f')$ with $C'(z)=C(z)$ for every $z\in Z\setminus\{z_0\}$, and $C'(z_0)= \bigvee_{y\in f'^{-1}(z_0)} B(y)<C(z_0)$. This implies that there is an $L$-set morphism $p:(C',C,id_Z)$ which in turn implies $id_Z$ is not admissible for $C,C'$, i.e $q:(C,C',id_Z)$ does not exist. Furthermore, $C'(\mathcal{U}(h)(g_1'(x)))=C'(\mathcal{U}(h)(g_2'(x)))$, because by hypothesis $\mathcal{U}(h)=f'$. Therefore, $h$ is a colimit cone over $g_1,g_2:A\rightrightarrows B$ but there is no $q:cod(f)\rightarrow cod(h)$ such that $q'\circ f' =h'$ (as $h'=f'$ and therefore $q'$ has to be $id_Z$). Therefore $f$ is not the initial colimit cone over $g_1,g_2:A\rightrightarrows B$, i.e not a coequalizer. Thus, by contradiction $f\in \mathcal{E}_{str}$.

\end{proof}

\section{Varieties and Algebras of L-sets}

\subsection{Varieties of $L$-sets}

The following definition of quasi-varieties and varieties on an arbitrary category is a generalization of the classic HSP theorem of Birkhoff\cite{diaconescubook}.
\begin{definition}
    In a category $\mathbb{C}$, given an inclusion system with small products, then a class of objects of $\mathbb{C}$, that is closed under isomorphisms is called a \emph{quasi-variety} if it is closed under small products and subobjects, and a \emph{variety} if it is futhremore closed under quotient representations.
\end{definition}

We will explore (quasi-)varieties on $Set(L)$ for both strong and closed inclusion systems.\smallbreak
 \begin{proposition} \textbf{Closed Inclusions}.
 Given $\mathcal{I}_{cl}$, let $M\subseteq L$, and the collection of all the $L$-sets that take values exclusively in $M$, which we denote as $[A]_M$. If for any $M'\subseteq M$, it holds that $\bigwedge_{l_i\in M'} l_i\in M$ then $[A]_M$ is a quasi-variety for $Set(L)$. Furthermore if $M$ is also upward-closed, then $[A]_M$ is a variety.
\end{proposition}

\begin{proof}
 Given an isomorphism $f:A\rightarrow B$, it holds that $A(x)=B(f'(x))$ and $f'$ is a bijection, therefore $A\in [A]_M$ and $B\in[A]_M$ are equivalent. 
 
 For subobjects let $A_j\in [A]_M$ and $i:A_i\hookrightarrow A_j\in \mathcal{I}_{cl}$. We have $A_i(x)= A_j(i'(x))$ and therefore $A_i\in [A]_M$.
 
 Let $\{A_j\}_{j\in J}\subseteq [A]_M$, such that $J$ is a set, and their product $A$ which exists as $L$ is a complete lattice \cite{goguenphd}. This product is defined as $A(x)=\bigwedge_{j\in J} A_j(x_j)$. $\{A_j\}_{j\in J}\subseteq [A]_M$ implies that $A_j(x_j)\in M$ for every $j\in J$, therefore by hypothesis $A(x)\in M$. 

Now let $e:A\rightarrow B$ an abstract surjection, with the carrier $e':X\rightarrow Y$, and $A\in [A]_M$. Then $A(x)\leq_L B(e'(x))$ however as $M$ is upward closed $A(x)\in M$ implies $B(e'(x))\in M$, for all $x\in X$. By $e'$ being surjective, this holds also for all $y\in Y$. Therefore $B\in [A]_M$.     
\end{proof} 
\smallbreak

\begin{proposition} \textbf{Strong Inclusions}. Given $\mathcal{I}_{str}$, let $M\subseteq L$, and the collection of all $L$-sets that take values exclusively in $M$, which we denote as $[A]_M$. If for any $M'\subseteq M$, it holds that $\bigwedge_{l_i\in M'}l_i\in M$ and $M$ is downward closed, then $[A]_M$ is a quasi-variety. If for any $M'\subseteq M$, it also holds that $\bigvee_{l_i\in M'}l_i\in M$, then it is a variety.
    
\end{proposition}

\begin{proof}
As in the closed inclusions, for closure under isomorphism $f:A\rightarrow B$, it holds that $A(x)=B(f'(x))$ and $f'$ is a bijection, therefore $A\in [A]_M$ and $B\in[A]_M$ are equivalent. Also closure under $\bigwedge$ implies closure under small products. Downward closure of $M$ implies the closure under subobjects (as the strong inclusion system does not have any additional constraint to the carriers). 

As for abstract surjections, let $A\in [A]_M$ and $e:A\rightarrow B\in\mathcal{E}_{str}$. Then $B(y)=\bigvee_{x\in e'^{-1}(y)}A(x)$. However closure under $\bigvee$ implies $B(e'(x))\in M$ and surjectivity implies that this holds for all of the carrier's objects. Therefore $B\in [A]_M$.    
\end{proof}

\begin{example} \emph{Classes generated by Principal Filters of $L$.}
    Given $l_0\in L$ the collection $\mathcal{V}_{l_0\leq_L}:=\{A\in |Set(L)|\,|\: l_0\leq_L A(x)\text{ for all } x\in\mathcal{U}(A)\}$ is a variety regarding $\mathcal{I}_{cl}$. Regarding $\mathcal{I}_{str}$ it is only downward closed when $l_0=0_L$, and therefore it is $Set(L)$ itself.
\end{example}
One would intuitively think that the dual situation would also hold, however this rests on the terminal object of $Set(L)$, i.e the singleton mapped to $1_L$. However, an upper-bounded class would not contain $1_{Set(L)}$ unless the class is the whole $Set(L)$.

\begin{example} \emph{Classes generated by Principal Ideals of $L$.}
    Given $l_0\in L\setminus\{1_L\}$ the collection $\mathcal{V}_{\leq_L l_0}:=\{A\in |Set(L)|\,|\: A(x)\leq_L l_0\text{ for all } x\in\mathcal{U}(A)\}$ is neither a variety, nor a quasi-variety for either $\mathcal{I}_{str}$ or $\mathcal{I}_{cl}$. 
    
    If the definition of varieties and quasi-varieties demanded them being closed on non-empty small products instead of small products then $\{A\in |Set(L)|\,|\: A(x)\leq_L l_0\text{ for all } x\in\mathcal{U}(A)\}$ would be a variety regarding $\mathcal{I}_{str}$, and a quasi-variety for $\mathcal{I}_{cl}$ as it is not upward closed.

    In the case that $l_0=1_L$, $\mathcal{V}_{\leq_L 1_L}= Set(L)$, and therefore it is a variety regarding both inclusion systems.
\end{example}

\begin{example}\emph{Singleton Carriers.}
    Let the collection of $L$-sets $\mathcal{V}_{\leq 1}:=\{A\in |Set(L)|\,|\: |\mathcal{U}(A)|\leq 1\}$, i.e. all the $L$-sets with singleton carriers, and also the empty $L$-set. It is a variety for both $\mathcal{I}_{cl}$ and $\mathcal{I}_{str}$. 
\end{example}
This class is obviously closed under subobjects. The product of a family of singleton sets is also a singleton set, while the empty product is also included. Finally, surjective functions do not raise the cardinality of a finite set. One can also observe that when the only relevant property to the class is regarding the carrier, then there is no difference for the two systems.

\begin{example}{Principal Ideals - Extended.}
    Given $l_0\in L$ the collection $\mathcal{V}_{\leq_L l_0}^{Cl} :=\mathcal{V}_{\leq_L l_0}\cup \mathcal{V}_{\leq 1} = \{A\in |Set(L)|\,|\: A(x)\leq_L l_0\text{ for all } x\in\mathcal{U}(A)\}\cup \{A\in |Set(L)|\,|\: |\mathcal{U}(A)|\leq 1\}$ is a variety regarding $\mathcal{I}_{str}$ and a quasi-variety regarding $\mathcal{I}_{cl}$.
\end{example}

Closure under subobjects is trivial in both systems. As for products, the empty product is in the $\mathcal{V}_{\leq 1}$ sub-collection. Now let a small product of $L$-sets in this class: if all of the $L$-sets have carriers of at-most one object, then so does the product. If there is at least one $L$-set from $\mathcal{V}_{\leq_L l_0}$, all its values are $\leq_L l_0$, and by the definition of the product so are the values of the product $L$-set, and therefore it also belongs in $\mathcal{V}_{\leq_L l_0}$. As for $\mathcal{E}-$morphisms, in $\mathcal{E}_{str}$ we already know that both sub-classes are closed under them.

\subsection{Reachable and Projective objects}

When the collection of categorical subobjects and their duals (quotient objects or co-subobjects) of a category is a set (alt. the set of the subobjects/co-subobjects is small) we call the category respectively \emph{well-powered} and \emph{cowell-powered}. One can generalize the definition of quotient objects taking morphisms from a class of abstract surjections $\mathcal{E}$ - then the corresponding property is named $\mathcal{E}-cowell$ powered.  For $Set(L)$ we have:

\begin{fact}
    Let $L$ be a partial order. $Set(L)$ is well-powered and cowell-powered. It is also $\mathcal{E}_{cl}-$cowell-powered.\par
    Let $L$ be a complete lattice. $Set(L)$ is $\mathcal{E}_{str}-$cowell-powered. 
\end{fact}

The first we get by \cite{goguenphd}\footnote{p.27-p.29}, and by $\mathcal{E}_{cl}=Epi$. The second being derived directly as $\mathcal{E}_{str}\subseteq Epi$, and therefore if $Epi/Iso$ is small then so is $\mathcal{E}_{str}/Iso$. $L$ being a complete lattice has to do only with defining $\mathcal{E}_{str}$.\smallbreak

\textbf{Initial and Reachable objects}. An object $A\in\mathbb{C}$ is $\mathcal{I}-$\emph{reachable} if it has no proper $\mathcal{I}-$subobjects, i.e if there exists any $i:B\hookrightarrow A\in \mathcal{I}$ it holds $B = A$. In a category with an inclusion system, that has an initial object $0_\mathbb{C}$, this definition is equivalent to the unique arrow $0_\mathbb{C}\rightarrow A$ being an abstract surjection\footnote{This is sometimes referred to in relevant literature \cite{wis2} as $\mathcal{E}-$generated.}. Intuitively this property is regarding how much of the structure of an object can be generated by the initial object.\cite{diaconescubook}

$Set(L)$ has the \emph{empty $L$-set} as an initial object, which we will denote as $\emptyset_L$. Any epimorphism from the empty $L$-set is an automorphism, as its carrier is a surjective function from the empty set. Therefore for any object in $|Set(L)|$, its unique reachable subobject is $\emptyset_L$ for any notion of abstract surjectivity that is at least as strict as being epi. Therefore the only $\mathcal{I}_{str}-/\mathcal{I}_{cl}-$reachable object of $Set(L)$ is the empty $L$-set.

Given a category with an initial object, small products, and an epi inclusion system in regards to which the category is co-well powered, it is known \cite{diaconescubook} that each quasi-variety for that category has a reachable initial object. $Set(L)$ fullfils this condition and therefore we expect all of its quasi-varieties to contain the empty $L$-set as their initial object. Every quasi-variety $\mathcal{Q}$ over the strong inclusion system in $Set(L)$ contains the empty $L$-set, by the property of being downwards-closed. Therefore the empty $L$-set is also the initial reachable object of $\mathcal{Q}$, i.e $0_{\mathcal{Q}}=\emptyset_L=0_{Set(L)}$. On the other hand, in the closed inclusion system for the "lower-bounded" variety, defined by the condition that for some $l_0\in L$, $l_0\leq_L A(x)$, the empty $L$-set fulfills it vacuously.

\textbf{Projectives.} Given a class $\mathcal{E}$ of morphisms in a category $\mathbb{C}$, an object $P$ is called $\mathcal{E}-$\emph{projective} if for every $e:A\rightarrow B\, \in\mathcal{E}$ and every $f:P\rightarrow B\,\in\mathbb{C}$ there is a morphism $g:P
\rightarrow A\,\in\mathbb{C}$ such that $f=e\circ g$.

\begin{tikzcd}
P \arrow[rrdd, "f"] \arrow[dd, "g"'] &  &   \\
                                     &  &   \\
A \arrow[rr, "e\in\mathcal{E}"]      &  & B
\end{tikzcd}
\smallbreak

\begin{proposition}
    In $Set(L)$, with $L$ a complete lattice:
    \begin{itemize}
        \item the $\mathcal{E}_{cl}-$projectives are exactly the $L$-sets that map all elements to $0_L$,
        \item the $\mathcal{E}_{str}-$projectives are the $L$-sets that have as values only completely non-empty join-prime elements of $L$.
    \end{itemize}
\end{proposition}
\begin{proof}
    $\mathcal{E}_{cl}-$\textbf{projectives}. Let $P:X\rightarrow L$, such that $P(x)=0_L$ for every $x\in X$, two morphisms $f:P\rightarrow B$ and $e:A\rightarrow B\in \mathcal{E}_{cl}$, and $A:Y\rightarrow L,\, B:Z\rightarrow L$. Define any function $g':X\rightarrow Y$, $g'(x)=y$ such that $y\in e'^{-1}(f'(x))$. The fibers $e'^{-1}(f'(x))$ are non-empty for all $x$ because $e'$ is a surjective function, and therefore such $g'$ exist\footnote{With AC one can take a representative for each fiber and construct a $g'$ explicitly.}. By definition any such $g'$ commutes the diagram of carriers. Whichever $g'$ we take is admissible, because $P(x) =0_L \leq_L A(g'(x))$ for every $x\in X$.
\smallbreak   
    Now suppose that there is some $x_0\in X$ such that $P(x_0)\neq 0_L$, and let an arbitrary $f:P\rightarrow B\,\in Set(L)$. This implies $B(f'(x_0)) \neq 0_L$. We need to show that there exists some $L$-set $A$ over the carrier $Y$ such that there is no $L$-set morphism $g$ commuting the triangle. Let\footnote{We actually only need an $L$-set that takes the value $0_L$ in the $e'-$fiber of $x_0$.} $A(y)=0_L$ for all $y\in Y$. Any surjective $e':Y\rightarrow Z$ is admissible for $A,B$. Let any $g':X\rightarrow Y$, then $A(g'(x_0))=0_L <_L P(x_0)$, therefore no admissible function exists from $P$ to $A$, i.e no $L$-set morphism to commute any such triangle involving $A$ as defined. Therefore $P$ is not $\mathcal{E}_{cl}-$projective. 
\smallbreak
    $\mathcal{E}_{str}-$\textbf{projectives}. Let $P:X\rightarrow L$ such that $P(x)$ is completely non-empty join-prime in $L$ for every $x\in X$. This means that for every $L'\subseteq L$ with\footnote{We demand non-empty join prime, as for $\emptyset$ it holds that $\bigvee\emptyset=0_L$, but $0_L\notin\emptyset$. However, as will be noted later there is no empty fiber (by surjectivity of $e'$) and therefore $\emptyset$ does not interfere with projectives.} $L'\neq\emptyset$, $P(x)\leq_L \bigvee_{l\in L'}l$ implies the existence of an element $l_0\in L'$ such that $P(x)\leq_L l_0$. Also let two morphisms $f:P\rightarrow B$ and $e:A\rightarrow B\,\in \mathcal{E}_{str}$ and $A:Y\rightarrow L,\, B:Z\rightarrow L$. Let the function $g':X\rightarrow Y$, $g'(x)=y\in e'^{-1}(f'(x))$ , and remember that the fibers $e'^{-1}(f'(x))$ are non-empty by surjectivity of $e'$. By $f\in Set(L)$ we have that $P(x)\leq_L B(f'(x))$, and by $e\in\mathcal{E}_{str}$ it holds that $B(z)=\bigvee_{y\in e'^{-1}(z)} A(y)$. Put together they give $P(x)\leq_L \bigvee_{y\in e'^{-1}(f'(x))} A(y)$. However, by $P(x)$ being completely (non-empty) join-prime there exists an $l_0\in L$ among all the values of $A(y)$ for the $y$ of that fiber such that $P(x)\leq_L l_0$. Therefore, we define\footnote{To be precise, we know that such a function exists, but in order to construct it we need AC.} $g':X\rightarrow Y$ to map each $x\in X$ to the element of its respective fiber $y_0$ such that $A(y_0)=l_0$. By the above arguments $e'\circ g' =f'$ and is also admissible for $P,A$.
\smallbreak
    
    If $P(x_0)$ is not completely (non-empty) join-prime in $L$ for some $x_0\in X$, there is no guarantee that there is such a value to be assigned among the elements of the corresponding fiber, and therefore that any of the $X\rightarrow Y$ functions that commute the carriers that will be admissible. To construct a counterexample, let $P:X\rightarrow L$ and choose a (non-empty) family $\{l_i\}_{i\in J}$ such that $P(x_0)\leq \bigvee_{i\in J}l_i$ and $P(x_0)\not\leq l_i$ for all $i\in J$. Also let an $L$-set $B:Z\rightarrow L$, an $L$-set morphism $f:P\rightarrow B$ with $f'(x_0)=z_0$ and $B(z_0)=\bigvee_{i\in J}l_i$. Finally, let an $L$-set $A:Y\rightarrow L$ such that there is some $e:A\rightarrow B\in \mathcal{E}_{str}$, such that $e'^{-1}(z_0)=\{y_i\}_{i\in J}$ and $A(y_i)=l_i$. 
    
    If $P$ is $\mathcal{E}_{str}-$projective, then there is some $g:P\rightarrow A$ such that $f=e\circ g$. This implies $f'=e'\circ g'$, which yields that $g'(x_0)\in e'^{-1}(z_0)$. However for any $y_i\in e'^{-1}(z_0)$ this means that $g'(x_0)=y_i$ implies $P(x_0)\leq_L A(g'(x_0)) =l_i \leq \bigvee_{i\in J}l_i$. However, by hypothesis, such an $l_i$ does not exist, and $P$ is not $\mathcal{E}_{str}-$projective.\footnote{For completeness reasons, one may want to consider that for any $x\neq x_0$, $f'(x)=z_x$, $e'(y_x)=z_x$, and $P(x)=A(y_x)=B(z_x)$. Under those assumptions it is direct that $f$ is admissible for $P,B$, and that $e\in \mathcal{E}_{str}$.}
   
\end{proof}

$\mathcal{E}$-projectivity is a generalization of the categorical notion of projectivity in inclusion systems. The original notion of projectivity is retrieved when $\mathcal{E}=Epi$. In~\cite{solovyov2} (Theorem 4.3) it is proven that the projective objects of $Set(L)$ are $A:X\rightarrow L$ such that $A(x)=0_L$ for all$x\in X$. Given that $\mathcal{E}_{cl}=Epi$ it follows that the $\mathcal{E}_{cl}$-projectives of $Set(L)$ are the projectives of $Set(L)$. As for the $\mathcal{E}_{str}$-projectives, as it is demonstrated in the previous proof, when the notion of abstract surjection is strengthened, the notion of projectivity is weakened.

We can conceptually interpret the $\mathcal{E}_{cl}-$projectives as exactly the \emph{false} elements, for their carrier sets.
For any $L$-set $A:X\rightarrow L$, we can construct an $\mathcal{E}_{cl}-$projective $P:X\rightarrow L$, where $P(x)=0_L$ for all $x\in X$. There is trivially an $L$-set morphism $(id_X,P,A)$, which is also an epimorphism, as its carrier is an identity.
\begin{corollary}
    $Set(L)$ has enough $\mathcal{E}_{cl}-$projectives. 
\end{corollary}

\begin{flushleft}
\textbf{Elements of Equational Definability}
\end{flushleft}

One of the most important applications of inclusion systems in abstract model theory is their use in generalizing the notions of varieties and axiomatizability/definability beyond classic $\Sigma$-algebras. They are a useful notion to generalize notions like subalgebras, and providing categoric analogues for Birkhoff's HSP theorem. \cite{diaconescubook}. There is a general downside, to the abstract category $\mathbb{C}$ not (generally) being structured by operations, and therefore having ordinary algebraic terms, which is also true for $Set(L)$, is the main problem. There are multiple approaches with which one can work - however they have one thing in common~\cite{castelnovo, milius, axiom, injectivity}: morphisms\footnote{Usually any variation of abstract surjection, from coequalizers\cite{coeq_equations}, to epimorphisms, to abstract surjections in inclusion systems \cite{axiom}, to filters of quotients given a factorization system \cite{milius}.} are used in the place of equations and/or constraints. In the same sense objects are considered as models, and a model $M$ satisfies an equation $A\rightarrow B$ if the morphisms $A\rightarrow M$ are factorizable\footnote{Whichever flavour, strengthening or weakening this notion has in each framework.} through $A\rightarrow B$.\par
We adopt the notion of an equation being an $\mathcal{E}-$morphism, let $e:A\rightarrow B$ and its satisfaction being $M\models e$ if every morphism $A\rightarrow M$ factors through $e$.

Rosu in \cite{axiom} considers an inclusive category $\mathbb{C}$ as a category of models, morphisms being interpretations, and $\mathcal{E}-$morphisms being constraints. The framework he constructs is as follows:
\begin{itemize}
    \item A \emph{conditional (semantic) equation} $(\forall A)\, e\text{ if } \hat{e}$, are two morphisms $e,\hat{e}\in\mathcal{E}$, both with domain $A$. The object $A$ is the \emph{quantifier object}, $\hat{e}$ is the \emph{hypothesis}, and $e$ is the \emph{conclusion}.
    \item An object $M$ called a \emph{model}, is said to \emph{satisfy} the equation ($M\models (\forall A)\, e\text{ if } \hat{e}$) if any morphism $A\rightarrow M$ (called an \emph{interpretation}) that is factorizable through $\hat{e}$ is also factorizable through $e$. This is naturally extended to sets of hypotheses.
    \item If the hypothesis is an isomorphism, then the equation $(\forall A)\, e$ is called \emph{unconditional} and a model $M$ satisfies it if all morphisms $A\rightarrow M$ are factorizable through $e$.
\end{itemize}

A collection of models is \emph{equationally axiomatizable} in regards to an inclusion system if there is some collection of semantic equations $Eq\subseteq\mathcal{E}$ such that every model in this collection satisfies all equations in $Eq$ and it contains all models that do so. It is \emph{conditionally axiomatizable} in a similar fashion if $CEq$ is a collection of conditional semantic equations.

In $Set(L)$ those notions are specified as follows:

$L$-set equations are, depending on the inclusion system of reference either $e\in\mathcal{E}_{str}$ or $e\in \mathcal{E}_{cl}$. 
\begin{proposition}
    An equation $e:A\rightarrow B$ in $Set(L)$, in regards to either the closed or strong inclusion system is satisfied by $M\in|Set(L)|$ if and only if both of the following hold:
    \begin{itemize}
        \item any morphism $f:A\rightarrow M$ has a carrier that identifies $e'$-fibers, i.e. all $x_i\in e'^{-1}(y)$ are mapped through $f'$ to the same $z\in \mathcal{U}(M)$.
        \item the uniquely defined $g':\mathcal{U}(B)\rightarrow \mathcal{U}(M)$ for each $f:A\rightarrow M$ is admissible
    \end{itemize}
\end{proposition}
\begin{proof}
    Let $e:A\rightarrow B\in\mathcal{E}$, and $M\models e$. Also let some $f:A\rightarrow M$. $M\models e$ implies $f$ factors through $e$, i.e. there exists some $g:B\rightarrow M$ such that $g\circ e =f$. Therefore the carrier morphism $g'$ is admissible and $g'\circ e' =f'$ for the carrier morphisms $e':X\rightarrow Y$, $g':Y\rightarrow \mathcal{U}(M)$, $f':X\rightarrow\mathcal{U}(M)$. $e'$ is surjective, and therefore all of its fibers are non-empty. However $g'\circ e' =f'$ implies that if $e'(x_1)=e'(x_2)$ then also $f'(x_1)=f'(x_2)$ for the commutativity to hold.
    
    The converse is direct. Let some $f:A\rightarrow M$ identifying $e'$-fibers, i.e if $e'(x_1)=e'(x_2)$ then $f'(x_1)=f'(x_2)$. Then the following mapping $g':\mathcal{U}(B)\rightarrow \mathcal{U}(M)$ is well defined: for each $x\in \mathcal{U}(A)$ define $g'(e'(x))=f'(x)$. However by $e'$ being surjective, every $y\in \mathcal{U}(B)$ can be written as $y=e'(x)$ for some $x\in\mathcal{U}(A)$, and thus $g'$ is a total function, such that $g'\circ e' = f'$. By the hypothesis that $g'$ is admissible for $B,M$ this determines an $L$-set morphism $g$ for which $g\circ e = f$, i.e $f$ is $e$-factorizable. By this holding for all $f:A\rightarrow M$, we get $M\models e$.
\end{proof}

While both inclusion systems have the same condition for models satisfying equations, this does not make the resulting satisfaction relations, in a sense, identical. For the strong inclusion system, $e$ has the extra condition for every $e$-fiber that $B(y)=\bigvee_{e(x)=y}A(x)$, i.e that it always follows the \emph{minimal} factorization. In a sense, given a carrier, it is the \emph{"lowest"} a carrier can get for it to be admissible. An equation in the closed system might impose a "higher" threshold for $M$ to satisfy it.

As for the conditional equation, if $M\models e$ then $M\models (\forall A)\,  e\text{ if } \hat{e}$. Also if $M\models \hat{e}$ and $M\models e\text{ if } \hat{e}$ then also $M\models e$. Both of the above are trivial from the definition of satisfaction. Those show that a conditional equation behaves similarly to the concept of \emph{implication}, therefore we can denote $\hat{e}\Rightarrow e$.

\begin{fact}
    Let $(\forall A)\,  e\text{ if } \hat{e}$ and $\hat{e}$ being factored by $e$, i.e. there is some $h$ such that $\hat{e}=h\circ e$. Then $(\forall A)\,  e\text{ if } \hat{e}$ is a \emph{tautology}.
\end{fact}

This happens because if a morphism $f: A\rightarrow M$ factors through $\hat{e}$ by some $g$ then $f=g\circ\hat{e} =g\circ h \circ e$ and therefore it factors through $e$. Furthermore if no morphism factors through $\hat{e}$, then the statement is vacuously true.

The previous fact plays into the intuition that for an equation to imply another, then its codomain should be "higher" that its implication. It would be interesting to inquire on how this property relates to properties involving scalar "metrics" of $L$-sets but this is out of the scope of this work. An even stronger condition would be that whenever $\bigvee cod(e)\leq_L \bigwedge cod(\hat{e})$, $\hat{e}$ factors through $e$.

\begin{proposition}
    Regarding the closed inclusion system, let an $L$-set $A$, and a surjection $e':\mathcal{U}(A)\rightarrow Y$, also let $e'$ be admissible for some $\{B_i\}_{i\in I}$. If there is a $j\in I$ such that $(e_j:A\rightarrow B_j)\in \mathcal{E}_{str}$, then $(\forall A)\,  e_j \text{ if } e_i$ is a tautology for all $e_i$.
\end{proposition}

\begin{proof}
    By the definition of $\mathcal{E}_{str}$, every admissible $e_i$ is factorized as $e_i=h\circ e_j$, for $h'=id_Y$.
\end{proof}

To be more descriptive, this proposition essentially says the following: given a surjection $e':X\rightarrow Y$ and an $L$-set $A: X\rightarrow L$, we take all the $L$-set morphisms "produced'' by the pair $(e', A)$. If the relevant  abstract surjection of the strong inclusion system is one of those $L$-set morphisms, then it is implied tautologicaly by all of the other $L$-set morphisms.

\begin{example}
    Every $L$-set in $\mathcal{V}_{l_0\leq_L}$ which is a variety of $\mathcal{I}_{cl}$ satisfies $e:(\{x\}\mapsto 0_L)\rightarrow(\{x\}\mapsto l_0)$. $e\in \mathcal{E}_{cl}$ and every morphism $(\{x\}\mapsto 0_L)\rightarrow A$ can be factored through $e$ by any other $g$ whose carrier $g'$ maps $x$ to $f'(x)\in \mathcal{U}(A)$. $g'$ is admissible as $l_0\leq_L A(y)$ for all $y\in \mathcal{U}(A)$, and therefore for $y=g'(x_0)$. 
\end{example}

\begin{example}
   The $L$-sets of the variety $\mathcal{V}_{\leq 1}$ satisfy:
   \begin{itemize}
       \item Every equation in $\mathcal{E}_{str}$.
       \item Exactly the equations $e:A\rightarrow B$ in $\mathcal{E}_{cl}$ for which $\bigvee A =\bigvee B$.
   \end{itemize}
\end{example}

$\boldsymbol{\mathcal{E}_{str}}$. Given $f:A\rightarrow M$, as $|\mathcal{U}(M)|=1$, $f'$ is a constant function. Then for every surjective $e:A\rightarrow B$, we can also take the constant $g':\mathcal{U}(B)\rightarrow \mathcal{U}(M)$ to get $g'\circ e' = f'$. As for the admissibility, the existence of $f$ implies that $\bigvee A\leq_L M(m)$ for the singleton $\mathcal{U}(M)=\{m\}$. Therefore, for every $e\in \mathcal{E}_{str}$ it holds that $B(e'(x))=\bigvee_{x\in e^{-1}(y)} A(x) \leq_L\bigvee A$ and therefore $\bigvee B\leq \bigvee_L A$. However $e'$ being admissible also implies $\bigvee A\leq_L \bigvee B$. Therefore $\bigvee B = \bigvee A \leq_L M(m)$, and thus $g'$ is admissible for $B,M$. Finally if no $f:A\rightarrow M$ exists (for example if $M$ is the empty $L$-set) then the condition is true vacuously.\par
$\boldsymbol{\mathcal{E}_{cl}}$. We have already shown that the equations for which $\bigvee A = \bigvee B$ are satisfied by the objects of $\mathcal{V}_{\leq 1}$ (it is exactly the same as in $\mathcal{E}_{str}$). Now let an $e:A\rightarrow B\in \mathcal{E}_{cl}$ such that $\bigvee B\not\leq_L \bigvee A$. Then there is some $y\in \mathcal{U}(B)$ such that $B(y) \not\leq_L\bigvee A$. Consider $M_0= \{m\}\rightarrow\bigvee A$. There is no admissible morphism $B\rightarrow M_0$. For the same $M_0$ there obviously exists an interpretation $f:A\rightarrow M_0$ as $A(x)\leq_L \bigvee A = M_0(m) =M_0(f'(x))$ for ever $x\in \mathcal{U}(A)$.

\section{Inclusion Systems in $L-$fuzzy algebras}

In this section, we lift the inclusion systems of $Set(L)$ to inclusion systems of $L-$fuzzy algebras, using the same method with which we lifted inclusion systems from $Set$ to $Set(L)$. For the scope of this work we treat algebras with fuzzy carrier sets, and crisp -but compatible- operators. This approach is classic in fuzzy theory, starting from the seminal paper of Rosenfeld on fuzzy subgroups of a group~\cite{fuzzygroups} and developing to other standard concrete algebraic structures like rings, ideals, fields, etc. (for a comprehensive review see Mordeson and Malik's book~\cite{fuzzybook}). The definitions of this section conceptually line up with this tradition, albeit with some technical differences. Algebras with fuzzy operators and fuzzy equality, albeit interesting, are presently out of our scope. We hope that by lifting inclusion systems to fuzzy algebras, we can single-handedly describe the inclusion systems of various concrete categories of fuzzy structures (like groups, rings, etc.).

\subsection{$L$-algebras and concrete examples}
Consider now the category of algebras\footnote{Not to be confused with $\sigma-$Algebras.} $Alg_\Sigma$ over a fixed algebraic signature $\Sigma$. It has $\Sigma$-algebras  $\mathcal{A}=(X,(\sigma_\mathcal{A})_{\sigma\in\Sigma})$ as objects, where functions $\sigma_\mathcal{A}:X^n\rightarrow X$ interpret each $n$-ary operation symbol $\sigma\in\Sigma$. Its morphisms $\hat{h}:\mathcal{A}\rightarrow \mathcal{B}$ are functions $h:X\rightarrow Y$ such that $h(\sigma_\mathcal{A}(x_1,...,x_n))=\sigma_\mathcal{B}(h(x_1),...,h(x_n))$. 

\begin{definition}\label{fuzzy_algebras}
    $Alg_\Sigma(L)$ is the category of $L$-fuzzy $\Sigma-$Algebras, i.e $\mathcal{A}=(A:X\rightarrow L, (\sigma_\mathcal{A})_{\sigma\in\Sigma})$. We will call $\mathcal{A}_c=(X, (\sigma_\mathcal{A})_{\sigma\in\Sigma})$ the \emph{carrier} algebra of $\mathcal{A}$. For the carrier algebra to be compatible with $A:X\rightarrow L$, each $\sigma_\mathcal{A}\in\Sigma$ must satisfy the following compatibility condition for all $(x_1,...,x_n)\in X^n$:
\begin{equation*}
  \bigwedge_{i=1}^n A(x_i)  \leq_L A(\sigma_\mathcal{A}(x_1,..., x_n))
\end{equation*}
The morphisms of this category $\hat{h}:\mathcal{A}\rightarrow\mathcal{B}$ are morphisms between the algebras of the carrier algebras $\hat{h}':\mathcal{A}_c\rightarrow \mathcal{B}_c$ such that the function $h':X\rightarrow Y$ is admissible for $A,B$.\footnote{In order to distinguish between an $L$-algebra and its $L$-set we use $\mathcal{A},A$ respectively. In order to distinguish between an $L$-algebra and its (crisp) carrier algebra and we use $_c$ for the carrier. For the morphisms the use of the $\hat{\_}$ or not distinguishes between the $L$-algebra morphism and the underlying $L$-set function, while we keep the use of $'$ for carrier functions.} 

\end{definition}

Note that under this definition for every constant $c$, i.e zero-arrity operator, it holds that $1_L =\bigwedge\emptyset \leq A(c)$. Therefore, it always is $A(c)=1_L$. We also consider an alternative definition where constants are not bound by the compatibility condition, but by the alternative one: 

\begin{definition}\label{alt_fuzzy_algebras}
$Alg_{\Sigma}^c(L)$ is the category of $L$-fuzzy $\Sigma$-Algebras as in Definition~\ref{fuzzy_algebras} where the compatibility condition holds for all $\sigma_\mathcal{A}\in\Sigma$ \emph{except constants}. All constants $c_\mathcal{A}$ follow the \emph{constant compatibility condition} $\bigvee_{x\in X}A(x)\leq_L A(c)$.
\end{definition}

Similar or related definitions are abundant in relevant literature, see $L$-valued subalgebras in~\cite{seselja,fokatonga}. Definition~\ref{fuzzy_algebras} choice for constants is similar to~\cite{kuraoka, fokatonga}, while Definition~\ref{alt_fuzzy_algebras} is closer to concrete examples. Another important related definition exists in~\cite{castelnovo}, that places no restriction on constants. However for particular algebraic theories, such as groups, the axioms imply maximal evaluations for constants, rendering it essentially the same as concrete examples used for our Definition~\ref{alt_fuzzy_algebras}, and utilizes the forgetful functor as we will do for most of this section, albeit to different ends.

\smallbreak

In the following examples we present the notions of fuzzy groups and fuzzy rings, as developed in the tradition started by Rosenfeld's seminal paper~\cite{fuzzygroups}. We show that they have a similar structure to Definitions \ref{fuzzy_algebras} and \ref{alt_fuzzy_algebras}, and their compatibility conditions are of that general form, for the specific case that $L=[0,1]$. There are two points of difference to our approach: a) those approaches usually talk about a (crisp) structure, and its \emph{fuzzy-substructures}. In that sense, our approach may be considered a slight generalization of scope (and not of substantial object). b) those approaches often demand the constants to have at least the supremum of all other values, which agrees with Definition~\ref{alt_fuzzy_algebras}. Finally, there are also various different variants of such categories that can be recovered (for example with lax homomorphisms) - we limit the scope of this work, knowing that there may be many variants that can be studied and developed in the future. Keeping those in mind we get:

\begin{example}
    \emph{Fuzzy groups} as developed in ~\cite{fuzzygroups} can be  encoded in $Alg_{\Sigma_{Grp}}^c([0,1])$, where $L=[0,1]$, and the signature is the usual algebraic signature of groups $\{*,^{-1},e\}$ 
    It has the following compatibility conditions for multiplication ($*:G\times G\rightarrow G$) and inverse ($^{-1}:G\rightarrow G$) , for a fuzzy set $A$:
    \begin{align*}
        A(x_1)\wedge A(x_2) \leq A(*(x_1,x_2))\\
        A(x) \leq A(x^{-1})
    \end{align*}
    and the identity is a constant. Involution of $^{-1}$ implies that actually $A(x) = A(x^{-1})$.
\end{example}

\begin{example}
    \emph{Fuzzy rings} (see~\cite{fuzzyrings1,fuzzyrings2}) in the same tradition are defined for $L=[0,1]$ and the algebraic signature on non-unital rings\footnote{Using a non-standard signature with binary subtraction instead of binary addition and unary subtraction is a choice made to follow the fuzzy ring literature. The usual operations can be recovered by $-x:=0-x$ and $x+y:=x- (-y)$.} $\{-,*,0\}$. We can encode it in $Alg_{\Sigma_{Rng}}^c([0,1])$.
    It has the following compatibility conditions for subtraction ($-:R\times R\rightarrow R$) and multiplication ($*:R\times R\rightarrow R$):
     \begin{align*}
        A(x_1)\wedge A(x_2) \leq A(*(x_1,x_2))\\
        A(x_1)\wedge A(x_2) \leq A(-(x_1,x_2))
    \end{align*}
    and the additive identity is constant.
\end{example}

Note that for unital rings there are various versions in literature, for example not having any constraint on multiplicative identity or even in any constant. We will not construct any more variations of $Alg_\Sigma(L)$ just to capture those. In general our later results apply if adjusted accordingly.
\smallbreak

\subsection{Inclusion systems in $L$-algebras}

Now that we have defined $Alg_\Sigma(L)$, we attempt to lift the inclusion systems in $Set(L)$ to inclusion systems in the category of fuzzy algebras, using the method defined by Rosu and Cazanescu in~\cite{wis1} as done previously to lift the inclusion system from $Set$ to $Set(L)$. In order to distinguish between said inclusion systems in $Set(L)$ and $Alg_\Sigma(L)$ (resp. $Alg_{\Sigma}^c(L)$) the notations $\mathcal{I}^{Set(L)}$ and $\mathcal{I}^{Alg_\Sigma(L)}$ (resp. $\mathcal{I}^{Alg_{\Sigma}^c(L)}$) will be used. The compatibility condition for operators affects whether a possible $L$-algebra homomorphism is possible to exist and will not affect at all the suitability of the forgetful functor or the sufficient conditions for an $L$-algebra homomorphism to be $\mathcal{U}$-initial/final, because all of those results begin with a hypothesis of existence for an $L$-algebra homomorphism.

\smallbreak
Let $\mathcal{U}:Alg_\Sigma(L)\rightarrow Set(L)$ be the forgetful functor that map $L$-algebras on their underlying $L$-sets and $L$-algebra morphisms to their underlying $L-$set morphisms.

\begin{lemma}
    The forgetful functor $\mathcal{U}:Alg_\Sigma(L)\rightarrow Set(L)$ is a suitable functor, in regards to the construction of inclusion systems in $Alg_\Sigma(L)$.
\end{lemma}
\begin{proof}
    Let two $L$-algebra homomorphisms $\hat{h_1},\hat{h_2}:\mathcal{A}\rightarrow\mathcal{B}$. Let $\mathcal{U}(\hat{h_1})=\mathcal{U}(\hat{h_2})$, which is $h_1=h_2$ as $L-$set morphisms for the carrier $L$-sets of the algebras, which in turn implies $h_1'=h_2'$ as functions for the carrier sets of the carrier $L$-sets. As for the operators $h_1'=h_2'$ implies $h_1'(\sigma_\mathcal{A}(x_1,...,x_n))=h_2'(\sigma_\mathcal{A}(x_1,...,x_n))$ which in turn implies $\sigma_\mathcal{B}(h_1'(x_1),...,h_1'(x_n)) = \sigma_\mathcal{B}(h_2'(x_1),...,h_2'(x_n))$. Therefore $\hat{h_1}=\hat{h_2}$, and $\mathcal{U}$ is faithful.

    Now let $\hat{t}:\mathcal{A}\rightarrow \mathcal{B}$ be an isomorphism in $Alg_\Sigma(L)$ and $\mathcal{U}(\hat{t})=id_{\mathcal{U}(\mathcal{A})}$. First $id_{\mathcal{U}(\mathcal{A})} = id_A$ and therefore $A=B$. Also $\hat{t}$ is an $L$-algebra homomorphism, and therefore $t'(\sigma_\mathcal{A}(x_1,...,x_n)) = \sigma_\mathcal{B}(t'(x_1),...,t'(x_n))$ which by $t'=id_X$ implies $\sigma_\mathcal{A}(x_1,...,x_n) = \sigma_\mathcal{B}(x_1,...,x_n)$. Therefore $\mathcal{A}=\mathcal{B}$.
\end{proof}

One can directly see that the same proof holds for $\mathcal{U}_{c}:Alg_{\Sigma}^c(L)\rightarrow Set(L)$

\begin{proposition}\label{alg_final}
    Let an $L$-algebra homomorphism $\hat{f}:\mathcal{A}\rightarrow\mathcal{B}$. If $f':X\rightarrow Y$ is surjective, then $\hat{f}$ is $\mathcal{U}-$final.
\end{proposition}
\begin{proof}
    Let $\hat{f}:\mathcal{A}\rightarrow\mathcal{B}$ in $Alg_\Sigma(L)$, and $A:X\rightarrow L,\, B:Y\rightarrow L$. Also let $\mathcal{C}\in |Alg_\Sigma(L)|$ with $C:Z\rightarrow L$ and $h:B\rightarrow C$ in $Set(L)$ for which $h\circ\mathcal{U}(\hat{f}) =\mathcal{U}(\hat{g})$ for some $\hat{g}:\mathcal{A}\rightarrow\mathcal{C}$. We will show that if $f'$ is surjective, then $\hat{h}:\mathcal{B}\rightarrow\mathcal{C}$ such that $\mathcal{U}(\hat{h})=h$ exists, i.e that there is such an $L$-algebra homomorphism.

    By $\hat{g}$ being an $L$-algebra homomorphism we have that $g'(\sigma_\mathcal{A}(x_1,...,x_n))=\sigma_\mathcal{C}(g'(x_1),...,g'(x_n))$. By $g=h\circ\mathcal{U}(\hat{f})$ we have that $g'=h'\circ f'$, and therefore the previous equality yields $h'(f'(\sigma_\mathcal{A}(x_1,...,x_n)))=\sigma_\mathcal{C}(h'(f'(x_1)),...,h'(f'(x_n)))$. But $\hat{f}$ is an $L$-algebra homomorphism, and therefore $h'(\sigma_\mathcal{B}(f'(x_1),...,f'(x_n)))=\sigma_\mathcal{C}(h'(f'(x_1)),...,h'(f'(x_n)))$. If $f'$ is surjective, for every $y\in Y$ there is some $x\in X$ such that $f'(x)=y$, and therefore $h'(\sigma_\mathcal{B}(y_1,...,y_n)))=\sigma_\mathcal{C}(h'(y_1),...,h'(y_n))$ holds for all $y\in Y$, i.e $\hat{h}$ is an $L$-algebra homomorphism.
\end{proof}

    Strictly speaking, in the proof the zero arrity operators were not checked. One can directly check the homomorphism condition for $h'$ for constants: Since $\hat{g}, \hat{f}$ preserve them as $L$-algebra homomorphisms, $g'=h'\circ f'$ yields $h'(c_\mathcal{B})=c_\mathcal{C}$. Also it is direct that the same holds for $\mathcal{U}_c$ and $Alg_{\Sigma}^c(L)$.

\begin{proposition}\label{alg_initial}
   Let an $L$-algebra homomorphism $\hat{f}:\mathcal{A}\rightarrow\mathcal{B}$. If $f':X\rightarrow Y$ is injective, then $\hat{f}$ is $\mathcal{U}-$initial.
\end{proposition}
\begin{proof}
   Let $\hat{f}:\mathcal{A}\rightarrow\mathcal{B}$ in $Alg_\Sigma(L)$, and $A:X\rightarrow L,\, B:Y\rightarrow L$. Also let $\mathcal{C}\in |Alg_\Sigma(L)|$ with $C:Z\rightarrow L$ and $h:C\rightarrow A$ in $Set(L)$ for which $\mathcal{U}(\hat{f})\circ h =\mathcal{U}(\hat{g})$ for some $\hat{g}:\mathcal{C}\rightarrow\mathcal{B}$. We will show that if $f'$ is injective, then $\hat{h}:\mathcal{C}\rightarrow\mathcal{A}$ such that $\mathcal{U}(\hat{h})=h$ exists, i.e that there is such an $L$-algebra homomorphism.

   By $\hat{g}$ being an $L$-algebra homomorphism we have that $g'(\sigma_\mathcal{C}(z_1,...,z_n))=\sigma_\mathcal{B}(g'(z_1),...,g'(z_n))$. By $g=\mathcal{U}(\hat{f})\circ h$ we have that $g'=f'\circ h'$, and therefore the previous equality yields $f'(h'(\sigma_\mathcal{C}(z_1,...,z_n)))=\sigma_\mathcal{B}(f'(h'(z_1)),...,f'(h'(z_n)))$. But by $\hat{f}$ being and $L$-algebra homomorphism
   this yields $f'(h'(\sigma_\mathcal{C}(z_1,...,z_n)))=f'(\sigma_\mathcal{A}(h'(z_1),...,h'(z_n)))$. If $f'$ is injective this implies that $h'(\sigma_\mathcal{C}(z_1,...,z_n))=\sigma_\mathcal{A}(h'(z_1),...,h'(z_n))$, i.e $\hat{h}$ is an $L$-algebra homomorphism.
\end{proof}

    One can directly check the homomorphism condition for $h'$ for constants: $f'(h'(c_\mathcal{C}))=f'(c_\mathcal{A})$, by injectivity of $f'$ yields $h'(c_\mathcal{C})=c_\mathcal{A}$. One can also directly verify that the proof holds for $\mathcal{U}_c$ and $Alg_{\Sigma}^c(L)$.

\smallbreak
Now denote $\mathcal{U}_{\mathcal{I}_{cl}}$,  $\mathcal{U}_{\mathcal{I}_{str}}$ the collection of $L$-algebra homomorphisms whose carriers are in $\mathcal{I}_{cl}$ and $\mathcal{I}_{str}$ of $Set(L)$ respectively. Similarly $\mathcal{U}_{\mathcal{E}_{cl}}$,  $\mathcal{U}_{\mathcal{E}_{str}}$ for $\mathcal{E}_{cl}$ and $\mathcal{E}_{str}$. Also we denote $Mono_{Set}$ all the $L$-algebra homomorphisms, whose carrier $L$-set morphisms have an injective carrier function, and $\mathcal{U}_{initial}$ (resp. $\mathcal{U}_{final}$) the $\mathcal{U}$-initial (resp. final) morphisms for $\mathcal{U}:Alg_\Sigma(L)\rightarrow Set(L)$. Then note that it holds that:
\begin{equation*}
    \mathcal{U}_{\mathcal{I}_{cl}}\subseteq \mathcal{U}_{\mathcal{I}_{str}} \subseteq Mono_{Set} \subseteq \mathcal{U}_{initial}
\end{equation*}
the first and second by definitions of $\mathcal{I}_{str}, \mathcal{I}_{cl}$ and injective functions, and the third by Proposition \ref{alg_initial}. Similarly, by definitions of $\mathcal{E}_{str}, \mathcal{E}_{cl}$ and Proposition \ref{alg_final} we get
\begin{equation*}
     \mathcal{U}_{\mathcal{E}_{str}}\subseteq \mathcal{U}_{\mathcal{E}_{cl}} = Epi_{Set} \subseteq \mathcal{U}_{final}
\end{equation*}
This implies a simplification of the conditions for the construction of inclusion systems defined in~\cite{wis1}. More specifically, the condition to construct the strong system\footnote{See Theorem 18 in~\cite{wis1}.} is:
\begin{equation*}
    \hat{f}\in\mathcal{E}^{Alg_\Sigma(L)} \text{ iff } \{\mathcal{U}(\hat{f})\in \mathcal{E}^{Set(L)} \text{ and } \hat{f}\in\mathcal{U}_{final}\}
\end{equation*}
but $\mathcal{U}(\hat{f})\in \mathcal{E}^{Set(L)}$ implies $\hat{f}\in\mathcal{U}_{final}$, regardless of $\mathcal{E}^{Set(L)}$ being the strong or closed system of $Set(L)$, provided that there exists such an $L$-algebra homomorphism. Similarly, the condition to construct the closed system\footnote{See Theorem 20 in~\cite{wis1}.} is 
\begin{equation*}
\hat{f}\in\mathcal{I}^{Alg_\Sigma(L)} \text{ iff } \{\mathcal{U}(\hat{f})\in\mathcal{I}^{Set(L)} \text{ and } \hat{f}\in\mathcal{U}_{initial}\}
\end{equation*}
but here $\mathcal{U}(\hat{f})\in\mathcal{I}^{Set(L)}$ implies $\hat{f}\in\mathcal{U}_{initial}$, again provided such an $L$-algebra homomorphism exists.

Before stating the following theorems on closed and strong inclusion systems on $L$-algebras it is worth noting that~\cite{castelnovo} also conclude on a proper factorization system on their category of $\Sigma$-fuzzy algebras that is the analogue to our closed inclusion system for $Alg_\Sigma^c(L)$, in a similar manner to what was discussed previously for the closed inclusion system on $Set(L)$, albeit again with a different method.

\begin{theorem}\label{fuzalgclosed}
    The \emph{closed inclusion system} of $Alg_\Sigma(L)$, denoted $\mathcal{I}_{cl}^{Alg_\Sigma(L)}$, is $\{\hat{i}:\mathcal{A}\rightarrow\mathcal{B}\in Alg_\Sigma(L)\,|\; i' \text{ is a set inclusion}\;\&\; A(x)=B(i'(x))\}$, i.e. $L$-algebra homomorphisms $\hat{i}$, whose underlying $L$-set morphism $i$ is an abstract inclusion in the closed inclusion system of $Set(L)$.

    Its abstract surjections are $\mathcal{E}_{cl}^{Alg_\Sigma(L)}=\{\hat{e}:\mathcal{A}\rightarrow\mathcal{B}\,|\: e'\text{ is surjective.}\}$, i.e. $L$-algebra homomorphisms $\hat{e}$, whose underlying $L$-set morphism $e$ is an abstract surjection in the closed inclusion system of $Set(L)$.
\end{theorem}

\begin{proof}
    First we prove the existence of factorizations. Let an $Alg_\Sigma(L)$-morphism $\hat{f}:\mathcal{A}\rightarrow \mathcal{C}$ with $A:X\rightarrow L$, $C:Z\rightarrow L$, and $f':X\rightarrow Z$. In the inclusion system of $Set$, the carrier function has the unique factorization $f'=i'\circ e'$ and name $cod(e')=Y$. The image of an algebra homomorphism (here of $\hat{f}'$) is also a (sub)algebra (of the homomorphism's codomain), as the underlying set is closed under the operations of its codomain. Therefore there exists $\mathcal{B}_c=(Y, \sigma_\mathcal{B}) \in Alg_\Sigma$ defined by the restriction of operators of $\mathcal{C}_c$, $\sigma_\mathcal{B}(y_1,...,y_n)= \sigma_\mathcal{C}(y_1,...,y_n)$, $y_i\in Y\subseteq Z$. It is immediate that $i'$ yields crisp algebra homomorphism $\hat{i}':\mathcal{B}_c\rightarrow \mathcal{C}_c$. The same can be said for $e'$, as it is $f'$ with codomain restriction to its image.
    
    We take $B:Y\rightarrow L$ defined as $B(y) = C(i'(y))$ (i.e by the maximal factorization of $f:A\rightarrow C$). The compatibility for $\mathcal{B}=(B,\sigma_\mathcal{B})$ is proven as follows:
    \begin{flalign*}
        &\bigwedge_{j=1}^n B(y_j) = \bigwedge_{j=1}^n C(i'(y_j)) \quad (\text{by }B(y)=C(i'(y)))\\
        &\leq_L C(\sigma_\mathcal{C}(i'(y_1),...,i'(y_n))\quad (\text{by compatibility for }\mathcal{C}) \\
        &= C(i'(\sigma_\mathcal{B}(y_1,...,y_n)))\quad (\hat{i}'\text{ is a (crisp) algebra homomorphism})\\
        &= B(\sigma_\mathcal{B}(y_1,...,y_n))\quad (\text{by }B(y) = C(i'(y)))
    \end{flalign*}
    Therefore $\mathcal{B}$ is an $L$-algebra.

    In order to show $\hat{e},\hat{i}$ are $L$-algebra homomorphisms we need to show $e,i$ are $L$-set morphisms. By definition $i'$ is admissible and $i\in \mathcal{I}^{Set(L)}_{cl}$. For $e$ we have (by $f'$ being admissible by hypothesis) $A(x)\leq_L C(f'(x)) = C(i'(e'(x))) = B(e'(x))$. By all of the above we conclude that $\hat{f}$ has a factorization which is exactly $\hat{f}=\hat{i}\circ\hat{e}$.
\smallbreak
    Given the existence of factorization, we use the constructions from~\cite{wis1}. For the construction from $\mathcal{U}$-final morphisms, given the previous observations we have that $\hat{f}\in\mathcal{E}_{cl}^{Alg_\Sigma (L)}$ if and only if $\mathcal{U}(\hat{f})\in\mathcal{E}_{cl}^{Set(L)}$, i.e. $f'$ is a surjection in $Set$. Then $\mathcal{I}_{cl}^{Alg_\Sigma (L)}$ is defined as $\{\hat{i}\in Alg_\Sigma(L)\,|\; \mathcal{U}(\hat{i})\in \mathcal{I}_{cl}^{Set(L)}\}$ which are exactly the $\hat{i}$ such that $i'$ are set inclusions such that $B(y)=C(i'(y))$.

    For the construction from $\mathcal{U}$-initial morphisms, given the previous observations we have that $\hat{f}\in\mathcal{I}_{cl}^{Alg_\Sigma (L)}$ if and only if $\mathcal{U}(\hat{f})\in\mathcal{I}_{cl}^{Set(L)}$, i.e. $f'$ is a set inclusion with $B(y)=C(f'(y))$. Then $\hat{g}\in\mathcal{E}_{cl}^{Alg_\Sigma (L)}$ if and only if $\mathcal{U}(\hat{g})\in \mathcal{E}_{cl}^{Set(L)}$, i.e $g$ is a surjection.

    Therefore the two methods of reflecting inclusion systems through $\mathcal{U}$, yield the same inclusion system as a result.   
\end{proof}

\begin{corollary}
    The closed inclusion system of $Alg_{\Sigma}^c(L)$ is the same with the one of $Alg_\Sigma(L)$.
\end{corollary}

\begin{proof}
    The proof is the same as in the case of $Alg_\Sigma(L)$. We only need to also prove the constant compatibility for $\mathcal{B}=(B,\sigma_\mathcal{B})$. For a constant $c$ we have $\bigvee_{y\in Y}B(y) = \bigvee_{y\in Y}C(i'(y)) = \bigvee_{y\in Y}C(y)\leq_L \bigvee_{z\in Z}C(z)\leq_L C(c) = C(i'(c)) = B(c)$.
    
    The second $=$ and the first $\leq_L$ hold by $i'$ being a set inclusion, while the second $\leq_L$ comes from the constant compatibility for $\mathcal{C}$.
\end{proof}

When starting from the strong inclusion system, there is an important additional condition. This is the first time in this study that we need distributivity of $\wedge$ over $\vee$. Simple lattice distributivity is not a strong enough condition, as the $e'$-fibers that index $\vee$ are possibly infinite. However complete distributivity is not needed as the arrities of operators (that index $\wedge$) are finite. Therefore the exact distributivity property we need is
\begin{equation*}
    x\wedge(\bigvee_{i\in J} y_i) = \bigvee_{i\in J}(x\wedge y_i)
\end{equation*}

A complete lattice with this property is a \emph{frame}. It is interesting that the lifting argument to prove the existence of the strong inclusion system presupposes more structure than that of the closed inclusion system. This mirrors the results of Section 2, where the closed inclusion system of $Set(L)$ requires $L$ being only a poset.

\begin{theorem}\label{th_3}
    Let $L$ be a frame. Then the \emph{strong inclusion system} of $Alg_\Sigma(L)$, denoted $\mathcal{I}_{str}^{Alg_\Sigma(L)}$, is $\{\hat{i}:\mathcal{A}\rightarrow\mathcal{B}\in Alg_\Sigma(L)\,|\; i' \text{ is a set inclusion}\}$, i.e. $L$-algebra homomorphisms $\hat{i}$, whose underlying $L$-set morphism $i$ is an abstract inclusion in the strong inclusion system of $Set(L)$.

    Its abstract surjections are $\mathcal{E}_{str}^{Alg_\Sigma(L)}=\{\hat{e}:\mathcal{A}\rightarrow\mathcal{B}\,|\: e'\text{ is surjective } \& \; B(y)= \bigvee_{e'(x)=y} A(x)\}$, i.e. $L$-algebra homomorphisms $\hat{e}$, whose underlying $L$-set morphism $e$ is an abstract surjection in the strong inclusion system of $Set(L)$.
\end{theorem}

\begin{proof}
    For the existence of factorizations, the proof is the same with Theorem \ref{fuzalgclosed} up until the existence of $\mathcal{B}_c=(Y,\sigma_\mathcal{B})\in Alg_\Sigma$.
     We take $B:Y\rightarrow L$ defined as $B(y) = \bigvee_{e'(x)=y}A(x)$ (i.e by the minimal factorization of $f:A\rightarrow C$). The compatibility for $\mathcal{B}=(B,\sigma_\mathcal{B})$ is proven as follows:
     \begin{flalign*}
        &\bigwedge_{j=1}^n B(y_j) = \bigwedge_{j=1}^n \bigvee_{e'(x_i)=y_i} A(x_i) \quad (\text{by } B(y)=\bigvee_{e'(x)=y} A(x))\\
        &= \bigvee_{e'(x_i)=y_i}\bigwedge_{j=1}^n A(x_j) \quad (\text{by frame infinite distributivity of } L)\\
        &\leq_L \bigvee_{e'(x_i)=y_i} A(\sigma_\mathcal{A}(x_1,...,x_n))\quad (\text{by compatibility for }\mathcal{A}) \\
        &\leq_L \bigvee_{e'(x)=\sigma_\mathcal{B}(y_1,...,yn)} A(x) \quad (\{\sigma_\mathcal{A}(x_1,...,x_n)\,|\:e'(x_j)=y_j\}\subseteq e'^{-1}(\sigma_\mathcal{B}(y_1,...,y_n)))\\
        &= B(\sigma_\mathcal{B}(y_1,...,y_n))\quad (\text{by }B(y) = \bigvee_{e'(x)=y} A(x))
    \end{flalign*}\footnote{The second to last step is explained by the inclusion of indexing sets $\{\sigma_\mathcal{A}(x_1,...,x_n)\,|\:e'(x_j)=y_j\}\subseteq e'^{-1}(\sigma_\mathcal{B}(y_1,...,y_n))$. This holds because, every element of the first set can be expressed as an element of the second as such: $e'(\sigma_\mathcal{A}(x_1,...,x_n))=\sigma_\mathcal{B}(e'(x_1),...,e'(x_n)) =\sigma_\mathcal{B}(y_1,...,y_n)$ by $e'$ being a (crisp) algebra homomorphism. }
In this case $e'$ is admissible by definition of $B(y)$, while for $i'$ (by the hypothesis that $f'$ admissible) we have $A(x)\leq_L C(f'(x)) =C(i'(e'(x))) = C(i'(y))$ and thus $B(y)= \bigvee_{e'(x)=y} A(x)\leq_L C(i'(y))$. Therefore $\hat{e},\hat{i}$ are $L$-algebra homomorphisms and $\mathcal{B}$ is an $L$-algebra yield the existence of factorizations for $\hat{f}$.

\smallbreak

Given the existence of factorization, we use the constructions from~\cite{wis1}. For the construction from $\mathcal{U}$-final morphisms, given the previous observations we have that $\hat{f}\in\mathcal{E}_{str}^{Alg_\Sigma (L)}$ if and only if $\mathcal{U}(\hat{f})\in\mathcal{E}_{str}^{Set(L)}$, i.e. $f'$ is a surjection in $Set$ such that $\bigvee_{f'(x)=y}A(x)=B(y)$ - or the $L$-algebra homomorphisms that are regular epimorphisms in $Set(L)$. Then $\mathcal{I}_{str}^{Alg_\Sigma (L)}$ is defined as $\{\hat{i}\in Alg_\Sigma(L)\,|\; \mathcal{U}(\hat{i})\in \mathcal{I}_{str}^{Set(L)}\}$ which are exactly the $\hat{i}$ such that $i'$ are set inclusions.

For the construction from $\mathcal{U}$-initial morphisms, given the previous observations we have that $\hat{f}\in\mathcal{I}_{str}^{Alg_\Sigma (L)}$ if and only if $\mathcal{U}(\hat{f})\in\mathcal{I}_{str}^{Set(L)}$, i.e. $f'$ is a set inclusion. Then $\hat{g}\in\mathcal{E}_{str}^{Alg_\Sigma (L)}$ if and only if $\mathcal{U}(\hat{g})\in \mathcal{E}_{str}^{Set(L)}$. And as in Theorem \ref{fuzalgclosed} the two methods of reflecting inclusion systems through $\mathcal{U}$, again yield the same inclusion system as a result.

\end{proof}

\begin{corollary}\label{str_in_alg_c}
If $L$ is a frame, then the strong inclusion system of $Alg_{\Sigma}^c(L)$ is the same with the one of $Alg_\Sigma(L)$.    
\end{corollary}

\begin{proof}
Similar to the closed inclusion system case, we only need to additionally prove the constant compatibility for $\mathcal{B}$. For a constant $c$: $\bigvee_{y\in Y}B(y)=\bigvee_{y\in Y}\bigvee_{e'(x)=y}A(x) = \bigvee_{x\in X} A(x) \leq_L A(c_\mathcal{A}) \leq \bigvee_{e(x)=c_\mathcal{B}}A(x) =B(c_\mathcal{B})$.  
\end{proof}

\subsection{Examples in Concrete Algebraic Structures and Regularity}

In~\cite{wis2} there is a short proof\footnote{Proposition 13.1} that is especially useful to our study: Let a category $\mathbb{C}$ with an inclusion system $(\mathcal{I}^\mathbb{C},\mathcal{E}^\mathbb{C})$. If $\mathbb{D}\hookrightarrow\mathbb{C}$ is a full subcategory and closed under (inclusion) sub-objects then $(\mathcal{I}^\mathbb{D},\mathcal{E}^\mathbb{D})$ constructed from the restrictions of $\mathcal{I}^\mathbb{C},\mathcal{E}^\mathbb{C}$ to $\mathbb{D}$ is an inclusion system for $\mathbb{D}$. Therefore, by showing that various categories of fuzzy structures are full subcategories of categories we already have an inclusion system for, and are closed regarding relevant subobjects, we may directly get their inclusion systems without having to reflect them through a suitable functor and its initial and final morphisms.

However there is the additional consideration that the crisp component of the concrete categories of structures we are studying are -in general- equational classes and therefore closed under subobjects. While we have not studied here the $L$-variants of those categories being varieties of $L$-algebras, the fact that both the inclusion systems reflect subobjects of (crisp) $Alg_\Sigma$ indicates that the closure under subobjects carry over.

\begin{lemma}\label{subobj_clos}
For any variety $\mathcal{V}$ of $Alg(\Sigma)$, $\mathcal{V}(L):=\{\mathcal{A}\in Alg^c_\Sigma(L)\,|\; \mathcal{A}_c\in\mathcal{V}\}$ is closed under (inclusion) subobjects (both closed and strong).
\end{lemma}
\begin{proof}
Let a variety $\mathcal{V}$ of $Alg(\Sigma)$ and let $\mathcal{V}(L)=\{\mathcal{A}\in Alg^c_\Sigma(L)\,|\; \mathcal{A}_c\in\mathcal{V}\}$. Also let $\hat{i}:\mathcal{A}\rightarrow \mathcal{B}$ for $\mathcal{I}^{Alg^c_\Sigma(L)}$ (either closed or strong) and $\mathcal{B}\in \mathcal{V}(L)$. $i'$ is a set inclusion for either system and by definition of $Alg_\Sigma(L)$, $i'$ is also a (crisp) $\Sigma$-algebra homomorphism, therefore preserving operations. Thus $\mathcal{A}_c$ is a $\Sigma$-subalgebra of $\mathcal{B}_c$ By being a variety $\mathcal{V}$ is closed under subalgebras, and therefore $\mathcal{A}_c\in \mathcal{V}$. By definition of $\mathcal{V}(L)$, it follows that $\mathcal{A}\in\mathcal{V}(L)$.
\end{proof}
Obviously this also holds for $Alg_\Sigma(L)$ instead of $Alg^c_\Sigma(L)$ with the same proof.

For the rest of this work, when we talk about the strong inclusion system in $L$-algebra categories, we consider $L$ a frame.

\begin{example}
Let the category of fuzzy groups $Grp(L):=\{\mathcal{A}\in Alg^c_{\Sigma_{Grp}}(L)\,|\;\mathcal{A}_c\in Grp\}$. It is direct that $Grp(L)$ is a full subcategory of $Alg^c_{\Sigma_{Grp}}(L)$, specifically the one of objects satisfying group axioms.

As for subobjects let a $\mathcal{B}\in|Grp(L)|$ and $\hat{i}:\mathcal{A}\hookrightarrow \mathcal{B} \in Alg^c_{\Sigma_{Grp}}(L)$. $i'$ is a set inclusion and $\hat{i}$ an algebra homomorphisms, therefore preserving operations. One can directly check the group axioms to see that $\mathcal{A}\in Grp(L)$, for both strong and closed inclusion systems.
\end{example}

\begin{corollary}
    The restriction of $\mathcal{E}_{str}^{Alg^c_{\Sigma_{Grp}}(L)}$, and $\mathcal{E}_{cl}^{Alg^c_{\Sigma_{Grp}}(L)}$ to $Grp(L)$ are $\mathcal{E}_{str}^{Grp(L)}$ and $\mathcal{E}_{cl}^{Grp(L)}$ respectively.
\end{corollary}

\begin{example}
Let the category of fuzzy rings\footnote{Not necessarily unital.} $Rng(L):=\{\mathcal{A}\in Alg^c_{\Sigma_{Rng}}(L)\,|\;\mathcal{A}_c\in Rng\}$. It is direct that $Rng(L)$ is a full subcategory of $Alg^c_{\Sigma_{Rng}}(L)$, specifically the one of objects satisfying ring axioms. The subobject argument is analogous to the example for $Grp(L)$ and is a case of Lemma~\ref{subobj_clos}.
\end{example}

\begin{corollary}
    The restriction of $\mathcal{E}_{str}^{Alg^c_{\Sigma_{Rng}}(L)}$, and $\mathcal{E}_{cl}^{Alg^c_{\Sigma_{Rng}}(L)}$ to $Rng(L)$ are $\mathcal{E}_{str}^{Rng(L)}$ and $\mathcal{E}_{cl}^{Rng(L)}$ respectively.
\end{corollary}

\smallbreak

\textbf{Epi Inclusion Systems}. In concrete categories, a morphism with a surjective undelying morphism is epi. Let $\mathcal{U}:\mathbb{C}\rightarrow Set$ be faithful and $\mathcal{U}(f)$ be surjective. Then $g_1\circ f=g_2\circ f$ implies $\mathcal{U}(g_1)\circ\mathcal{U}(f) =\mathcal{U}(g_2)\circ\mathcal{U}(f)$. By surjectivity of $\mathcal{U}(f)$ it follows that $\mathcal{U}(g_1) =\mathcal{U}(g_2)$, which by faithfulness of $\mathcal{U}$ is $g_1=g_2$, i.e $f$ is an epimorphism.
\smallbreak
Therefore $\mathcal{E}_{str}^{Alg_\Sigma(L)}$, $\mathcal{E}_{cl}^{Alg_\Sigma(L)}$, $\mathcal{E}_{str}^{Alg^c_\Sigma(L)}$, and $\mathcal{E}_{cl}^{Alg^c_\Sigma(L)}$ are epi inclusion systems in their respective categories\footnote{Remember that the forgetful functor to $Set(L)$, and the forgetful functor $Set(L)\rightarrow Set$ is also faithful. Therefore their composite functor is also faithful.}, with the restrictions of $\mathcal{E}_{str}^{Alg^c_\Sigma(L)}$ and $\mathcal{E}_{cl}^{Alg^c_\Sigma(L)}$ to $Grp(L)$ and $Rng(L)$ being epi in the respective categories. In $Grp$ the reverse is also true \cite{groupepi} and therefore (also using the following Lemma) $\mathcal{E}_{str}^{{Grp}(L)}\subseteq \mathcal{E}_{cl}^{Grp}(L) = \mathcal{E}pi_{Grp(L)}$. In the category of $L$-rings this is not immediate as the reverse does not hold for $Rng$, with the best known example being $\mathbb{Z}\hookrightarrow \mathbb{Q}$ being an epi but not a surjection.

A more general result that can help in identifying the relation between epimorphisms, regular epimorphisms and morphisms with surjective carrier in $Set$, for all of those categories is the following:
\begin{lemma}
    Let $F:\mathcal{V}(L)\rightarrow \mathcal{V}$ for any variety of $Alg_\Sigma$, such that $F(\mathcal{A})= \mathcal{A}_c$. Then $\hat{f}$ is epi in $\mathcal{V}(L)$ if and only if $F(\hat{f})$ is\footnote{In previous notation $\hat{f}'$.} epi in $\mathcal{V}$.
\end{lemma}

\begin{proof}
    Let $F(\hat{f})$ be epi and $\hat{g}\circ\hat{f}=\hat{h}\circ\hat{f}$. The equation yields $F(\hat{g})\circ F(\hat{f})=F(\hat{h})\circ F(\hat{f})$, but $F(\hat{f})$ is epi, so $F(\hat{g})=F(\hat{h})$. By faithfulness of $F$ it implies $\hat{g}=\hat{h}$, i.e $\hat{f}$ is epi.

    Let $\hat{f}$ be epi and $g\circ F(\hat{f})= h\circ F(\hat{f})$. Denote the codomain of $g,h$, a crisp $\Sigma$-algebra, as $\mathcal{H}$. $\mathcal{H}$ can be extended to an object of $\mathcal{V}(L)$ by equipping its carrier set $X$ with the constant $L$-set $H:X\rightarrow L$ such that $H(x) =1_L$ for all $x\in X$, we name this $\mathcal{H}^{1_L}$. Denote the domain of $g,h$ as $\mathcal{B}_c$. It is direct that any $\mathcal{B}_c\rightarrow \mathcal{H}$ has an extention to an $L$-algebra morphism $\mathcal{B}\rightarrow \mathcal{H}^{1_L}$, as any relevant underlying function is admissible. Therefore we denote $\hat{g},\hat{h}:\mathcal{B}\rightarrow \mathcal{H}^{1_L}$ the $L$-algebra homomorphisms whose $F-$images are $g,h$ respectively. Therefore, $g\circ F(\hat{f})= h\circ F(\hat{f})$ implies $\hat{g}\circ\hat{f}=\hat{h}\circ\hat{f}$, which by $\hat{f}$ being epi yields $\hat{g}=\hat{h}$ and therefore $F(\hat{g})=F(\hat{h})$, which is $g=h$. Therefore $F(\hat{f})$ is epi.
\end{proof}

We can generalize the use $1_L$-valued $L$-algebra to a functor $\mathcal{F}_{1,L}:\mathcal{V}\rightarrow\mathcal{V}(L)$. Its arrow function is $g\mapsto\hat{g}$ with the same underlying crisp homomorphism. $F$ is a left-adjoint to $\mathcal{F}_{1,L}$, i.e
\begin{equation*}
    Hom_\mathcal{V}(F(\mathcal{C}),\mathcal{D}_c) \cong Hom_{\mathcal{V}(L)}(\mathcal{C},\mathcal{F}_{1,L}(\mathcal{D}_c))
\end{equation*}
This is true as for any $\mathcal{V}$-morphism $F(\mathcal{C})\rightarrow \mathcal{D}_c$ the corresponding $\mathcal{V}(L)$-morphism $\mathcal{C}\rightarrow \mathcal{D}$ exists, as the $L$-set morphism $C\rightarrow D$ is always admissible as $D(y)=1_L\geq_L C(x)$ for all $x\in\mathcal{U}(C)$ and all $y\in\mathcal{U}(D)$. Also any $\mathcal{V}(L)$-morphism $\mathcal{C}\rightarrow \mathcal{F}_{1,L}(\mathcal{D})$ corresponds to an underlying $\mathcal{V}$-morphism from $F(\mathcal{C})\rightarrow \mathcal{D}_c$.
\smallbreak

\textbf{Regularity}.  It is known that in any variety of algebras the regular epimorphisms are exactly the morphisms whose underlying function is surjective\footnote{Generally well known, for reference in the generality of the statement see~\cite{granmarino}}. This extends to $Alg_\Sigma$ as it is a variety itself for the empty set of equations. In the category of groups all epimorphisms are regular~\cite{groupepi}, and therefore $Surj(Grp) = \mathcal{E}pi_{Grp} = Reg\mathcal{E}pi_{Grp}$.

\begin{theorem}
    Let $L$ be a frame. Then the regular epimorphisms of $Alg_\Sigma(L)$ are exactly the elements of $\mathcal{E}^{Alg_\Sigma(L)}_{str}$, i.e the strong inclusion system of $Alg_\Sigma(L)$ is a regular inclusion system.

    The same hold for $Alg_\Sigma^c(L)$.
\end{theorem}

\begin{proof}
    $\mathcal{E}_{str}^{Alg_\Sigma (L)} \subseteq Reg\mathcal{E}pi_{Alg_\Sigma(L)}$. Let $\hat{f}:\mathcal{B}\rightarrow \mathcal{C}$ be an $L-$algebra homomorphism, for some $L$-sets $B:Y\rightarrow L, C:Z\rightarrow L$, such that $C(z) = \bigvee_{f'(y)=z} B(y)$ and $f'$ is surjective. By definition of $L$-algebra homomorphisms, $F(\hat{f}):\mathcal{B}_c\rightarrow\mathcal{C}_c$ is a $\Sigma$-algebra homomorphism, and by $f'$ being surjective, $F(\hat{f})$ is a regular epimorphism in $Alg_\Sigma$. Let the pair $\overline{g_1},\overline{g_2}:K\rightarrow \mathcal{B}_c$ be a pair that $F(\hat{f})$ is the coequalizer to, it follows that $F(\hat{f})\circ \overline{g_1} = F(\hat{f})\circ \overline{g_2}$. Let $X$ be the carrier set of $K$, and define an $L$-set $A:X\rightarrow L$ as $A(x):=B(g_1'(x))\wedge B(g_2'(x))$, where $g_1',g_2'$ are the underlying carrier functions of $\overline{g_1},\overline{g_2}$ respectively. However the definition of $A(x)$ implies $A(x)\leq_L B(g_1'(x))$ and $A(x)\leq_L B(g_2'(x))$ for all $x\in X$. Therefore, $g_1',g_2':X\rightarrow Y$ are admissible for $A,B$, and $\mathcal{A}=(A,\sigma_\mathcal{A})$ is an $L$-algebra with $F(\mathcal{A})=K$ because:
    \begin{flalign*}
        &\bigwedge_{j=1}^n A(x_j) = \bigwedge_{j=1}^n (B(g_1'(x_j))\wedge B(g_2'(x_j))) \quad (\text{by definition of $A$})\\
        &= (\bigwedge_{j=1}^n B(g_1'(x_j)))\wedge (\bigwedge_{j=1}^n B(g_2'(x_j)))\\
        &\leq_L B(\sigma_\mathcal{B}(g_1'(x_1),...,g_1'(x_n)))\wedge B(\sigma_\mathcal{B}(g_2'(x_1),...,g_2'(x_n))) \quad (\text{by compatibility cond. of } \mathcal{B})\\
        & = B(g_1'(\sigma_K(x_1,...,x_n)))\wedge B(g_2'(\sigma_K(x_1,...,x_n))) \quad (\overline{g_1},\overline{g_2}\text{ are $\Sigma$-algebra homomorphisms})\\
        & = A(\sigma_K(x_1,...,x_n)).
    \end{flalign*}
    As for the constants we have $A(c_K) =B(g_1'(c_K))\wedge B(g_2'(c_K)) =B(c_\mathcal{B})\wedge B(c_\mathcal{B}) = B(c_\mathcal{B}) =1_L$.
    
   Therefore $g_1',g_2'$ define $L$-algebra homomorphisms $\hat{g_1},\hat{g_2}$, for which (by the equation for $Alg_\Sigma$ it follows\footnote{From $F(\hat{f}\circ\hat{g_1})=F(\hat{f})\circ\overline{g_1} = F(\hat{f})\circ \overline{g_2} = F(\hat{f}\circ \hat{g_2})$ and $F$ is faithful.} that $\hat{f}\circ\hat{g_1}=\hat{f}\circ\hat{g_2}$.
    \smallbreak

    Now let some $\hat{h}:\mathcal{B}\rightarrow\mathcal{D}$, for some $D:W\rightarrow L$, for which it holds that $\hat{h}\circ\hat{g_1}=\hat{h}\circ\hat{g_2}$. By $F:Alg_\Sigma(L)\rightarrow Alg_\Sigma$ it yields $F(\hat{h})\circ \overline{g_1} = F(\hat{h})\circ \overline{g_2}$. But $F(\hat{f})$ is the coequalizer for that pair, therefore there is a unique $\overline{q}:\mathcal{C}_c\rightarrow \mathcal{D}_c$ such that $\overline{q}\circ F(\hat{f}) =F(\hat{h})$.

    The underlying function of $\overline{q}$ is $q':Z\rightarrow W$ and the equation on $\Sigma$-algebra homomorphisms implies $q'\circ f' =h'$. By definition of $f$ we have $C(z) = \bigvee_{f'(y)=z}B(y)$. By admissibility of $h'$ we have $B(y)\leq_L D(h'(y))$. By the function commutativity this yields $B(y)\leq D(q'(f'(y))) =D(q'(z))$ for every $y\in f'^{-1}(z)$. In turn this implies $\bigvee_{f'(y)=z}B(y)\leq_L D(q'(z))$, and therefore $q'$ is admissible for $C,D$. Therefore $\overline{q}$ being a $\Sigma$-algebra homomorphism determines $\hat{q}:\mathcal{C}\rightarrow\mathcal{D}$ an $L$-algebra homomorphism, and $\hat{q}\circ\hat{f}=\hat{h}$. The uniqueness follows from uniqueness in $Alg_\Sigma$. Therefore $\hat{f}$ is a coequalizer for $\hat{g_1},\hat{g_2}$, and therefore a regular epimorphism.
    \smallbreak
    For $Alg_\Sigma^c(L)$ the proof is the same but we also need the constant compatibility condition for $A$:
    \begin{equation*}
        \bigvee_{x\in X}A(x) = \bigvee_{x\in X}(B(g_1'(x))\wedge B(g_2'(x))) \leq_L \bigvee_{x\in X}B(g_1'(x)) \leq_L \bigvee_{y\in Y} B(y) \leq_L \mathcal{B}(c_\mathcal{B}) = A(c_K) 
    \end{equation*}

    \smallbreak
    
    $Reg\mathcal{E}pi_{Alg_\Sigma(L)}\subseteq \mathcal{E}_{str}^{Alg_\Sigma (L)}$. $F$ is left adjoint, and therefore preserves coequalizers. Therefore for every $\hat{f}\in Reg\mathcal{E}pi_{Alg_\Sigma(L)}$ it follows $F(\hat{f})\in Reg\mathcal{E}pi_{Alg_\Sigma}$, i.e. $f'$ is surjective.

    Now let $\hat{f}:\mathcal{B}\rightarrow\mathcal{C}$ be the coequalizer to $\hat{g_1},\hat{g_2}:\mathcal{A}\rightarrow\mathcal{B}$, with $A:X\rightarrow L$, $B:Y\rightarrow L$, and $C:Z\rightarrow L$. By the previous argument $F(\hat{f})$ is a $\Sigma$-algebra homomorphism and $f'$ is surjective. Let $f\notin \mathcal{E}_{str}^{Alg_\Sigma (L)}$. Therefore there must be some $z_0\in Z$ such that $C(z_0) \neq \bigvee_{f'(y)=z_0} B(y)$, which by $f$ being an $L$-set morphism yields $\bigvee_{f'(y)=z_0} B(y) <_L C(z_0)$.

    Let an $L$-set $D:Z\rightarrow L$ such that $D(z)=\bigvee_{f'(y)=z}B(y)$ for all $z\in Z$. By $L$ being a frame implies the existence of $\mathcal{E}_{str}^{Alg_\Sigma(L)}$, and therefore $f'$ is admissible for $B,D$, and we name the $L$-set morphism $h:(B,D,f')$. By Theorem~\ref{th_3} $\mathcal{D}$ with carrier $D$ and $F(\mathcal{D})=\mathcal{C}_c$ is an $L$-algebra. Therefore we can define $\hat{h}:\mathcal{B}\rightarrow \mathcal{D}$ such that $F(\hat{h}) = F(\hat{f})$ and its $L-$set carrier morphism is $h$. However it holds that:
    \begin{flalign*}
        & F(\hat{h}\circ\hat{g_1}) = F(\hat{h})\circ F(\hat{g_1}) = F(\hat{f})\circ F(\hat{g_1})\\
        & =F(\hat{f})\circ F(\hat{g_2}) \quad (\text{by }F(\hat{f}) \text{ a coequalizer})\\
        & = F(\hat{h}) \circ F(\hat{g_2)} = F(\hat{h}\circ\hat{g_2}) 
    \end{flalign*}
    But by $F$ being faithful this implies $\hat{h}\circ \hat{g_1}=\hat{h}\circ\hat{g_2}$.

    By $\hat{f}$ being a coequalizer to $\hat{g_1},\hat{g_2}$, the last argument implies that there is some $L$-algebra morphism $\hat{q}:\mathcal{C}\rightarrow\mathcal{D}$ such that $\hat{q}\circ\hat{f}=\hat{h}$. Therefore $q'\circ f'=h' =f'$ and therefore $q'=id_Z$.

    However, $id_Z$ is not admissible for $C,D$, because, for $z_0$ we have $D(z_0) = \bigvee_{f'(y)=z_0} B(y) <_L C(z_0)$. Therefore the required $\hat{q}$ does not exist, which implies $\hat{f}$ is not a coequalizer, which is a contradiction. Therefore $\hat{f}\in \mathcal{E}_{str}^{Alg_\Sigma(L)}$.

    The proof for $Alg_\Sigma^c(L)$ is the same. By Corollary \ref{str_in_alg_c} the $D$ of the proof also satisfies the constant compatibility condition.

\end{proof}

Note that $L$ being a frame is only used to assert the existence of the strong inclusion system in the categories of $L$-algebras.

\subsection*{Acknowledgments}
We would like to thank Răzvan Diaconescu for his helpful comments in multiple stages of this work, which helped expand the scope of this paper substantially and significantly.\newline
The first author was supported by NTUA E.L.K.E PhD scholarship, the second is the PhD advisor.

% ------------------------------------------------------------------------
------------------------------------------------------------------------

% ------------------------------------------------------------------------
\end{document}